\documentclass[lettersize,journal]{IEEEtran}
\usepackage{amsmath,amssymb,amsfonts}
\usepackage{array,booktabs,multirow,tabularx}
\usepackage{algorithm,algorithmic}
\usepackage{graphicx}
\usepackage{url}
\usepackage{cite}
\usepackage[T1]{fontenc}
\usepackage{newtxmath}
\usepackage{xcolor}
\usepackage{listings}
\usepackage{tcolorbox}
\tcbuselibrary{breakable,skins}
\usepackage[hidelinks]{hyperref}

\definecolor{promptborder}{HTML}{587987}
\definecolor{promptheading}{HTML}{D2EFF7}
\newtcolorbox[auto counter]{modelgenerationprompt}[1][]{
  title={Prompt~\thetcbcounter. Model Generation\hfill LLM Agent},
  colback=black!5,
  colframe=promptborder,
  colbacktitle=promptheading,
  coltitle=black,
  fonttitle=\footnotesize\bfseries,
  fontupper=\footnotesize\ttfamily\raggedright,
  boxrule=.55pt,
  titlerule=.45pt,
  arc=2pt,
  boxsep=0pt,
  left=6pt, right=6pt, top=5pt, bottom=5pt,
  toptitle=3pt, bottomtitle=3pt,
  before skip=6pt, after skip=6pt,
  #1
}

\tcbset{supplementbox/.style={
  breakable,
  colback=black!5,
  colframe=promptborder,
  colbacktitle=promptheading,
  coltitle=black,
  fonttitle=\footnotesize\bfseries,
  fontupper=\footnotesize\raggedright,
  boxrule=.55pt,
  titlerule=.45pt,
  arc=2pt,
  boxsep=0pt,
  left=6pt, right=6pt, top=5pt, bottom=5pt,
  toptitle=3pt, bottomtitle=3pt,
  before skip=6pt, after skip=6pt
}}
\newtcolorbox[use counter from=modelgenerationprompt]{agentprompt}[2][]{
  supplementbox,
  title={Prompt~\thetcbcounter. #2\hfill LLM Agent},
  #1
}
\newtcolorbox[auto counter]{servicepacket}[2][]{
  supplementbox,
  title={Specification~\thetcbcounter. #2},
  #1
}

\definecolor{allocationframe}{HTML}{ACB7BE}
\definecolor{allocationheading}{HTML}{F0F4F6}
\definecolor{allocationstring}{HTML}{204D69}
\definecolor{allocationvalue}{HTML}{764A2C}
\lstdefinestyle{allocationjson}{
  basicstyle=\ttfamily\footnotesize,
  columns=fullflexible,
  keepspaces=true,
  showstringspaces=false,
  morestring=[b]",
  stringstyle=\color{allocationstring},
  morekeywords={true,false,null},
  keywordstyle=\color{allocationvalue},
  aboveskip=0pt,
  belowskip=0pt,
  literate=*
    {0}{{\textcolor{allocationvalue}{0}}}1
    {1}{{\textcolor{allocationvalue}{1}}}1
    {2}{{\textcolor{allocationvalue}{2}}}1
    {3}{{\textcolor{allocationvalue}{3}}}1
    {4}{{\textcolor{allocationvalue}{4}}}1
    {5}{{\textcolor{allocationvalue}{5}}}1
    {6}{{\textcolor{allocationvalue}{6}}}1
    {7}{{\textcolor{allocationvalue}{7}}}1
    {8}{{\textcolor{allocationvalue}{8}}}1
    {9}{{\textcolor{allocationvalue}{9}}}1
}

\begin{document}
\pagestyle{plain}
\title{ISL-OR-Agent: Autonomous Optimization Modeling for Traffic Engineering in LEO Satellite Networks}
\author{Pengcheng Luo and Bowen Zhang%
\thanks{This work was supported by the National Science and Technology Major Project of China under Grant 2025ZD1602400. \emph{(Corresponding author: Bowen Zhang.)}}%
\thanks{Pengcheng Luo and Bowen Zhang are with Ningbo Artificial Intelligence Institute, Shanghai Jiao Tong University, Ningbo 315000, China, and also with the School of Automation and Intelligent Sensing, Shanghai Jiao Tong University, Shanghai 200240, China, and the Key Laboratory of System Control and Information Processing, Ministry of Education of China, Shanghai 200240, China (e-mail: luopeng69131@sjtu.edu.cn; bwz96sco@sjtu.edu.cn).}%
\thanks{The source code will be made available at \protect\url{https://github.com/luopeng69131/ISL-OR-Agent}.}%
}

\maketitle
\thispagestyle{plain}

\begin{abstract}
Low Earth orbit satellite networks such as Starlink can relay traffic across satellites to multiple ground gateways, helping sustain broadband service during congestion or outages. Meeting bandwidth and delay guarantees in these networks requires coordinating flow admission, gateway selection, and per-path rates. Most satellite traffic engineering methods assume a predefined formulation, leaving operators to translate new service rules into optimization constraints and solver code. We propose \emph{ISL-OR-Agent}, a framework that automates mathematical modeling and solving for multi-gateway satellite traffic engineering. A large language model (LLM) agent maps service rules to constraints and uses executable rule checks to refine the model and solver code, yielding a reusable program that produces independently verifiable allocations. In simulations of 256- and 512-satellite networks based on Starlink orbital data, ISL-OR-Agent achieves the highest mean weighted admission for guaranteed traffic among the evaluated state-of-the-art methods under both candidate-path settings. A single generated program also finds optimal allocations in under one second on each of 54 scalability instances, with up to 384 concurrent flows. These results show how automated modeling can help satellite networks accommodate new service rules while maintaining high-quality allocations as the number of flows grows.
\end{abstract}


\section{Introduction}
\label{sec:introduction}
\subsection{Background and Motivation}
\IEEEPARstart{L}{ow} Earth orbit (LEO) satellite networks extend broadband coverage to areas with limited terrestrial infrastructure and can provide an alternative when terrestrial links fail~\cite{dou2025spacehelper}. A user terminal sends traffic to a satellite, which forwards it to the Internet through a ground gateway. A gateway outage can therefore interrupt service for users whose satellite links remain available. In Starlink, laser inter-satellite links (ISLs) allow traffic to cross the constellation and return to Earth through an operating gateway elsewhere. During the April 2025 blackout in Spain and Portugal, Starlink reports that it rerouted traffic over these links to gateways in Italy after Spanish ground stations lost power~\cite{spacex2025progress,spacexemergencyresponse}.

\begin{figure}[!t]
\centering
\includegraphics[width=\columnwidth]{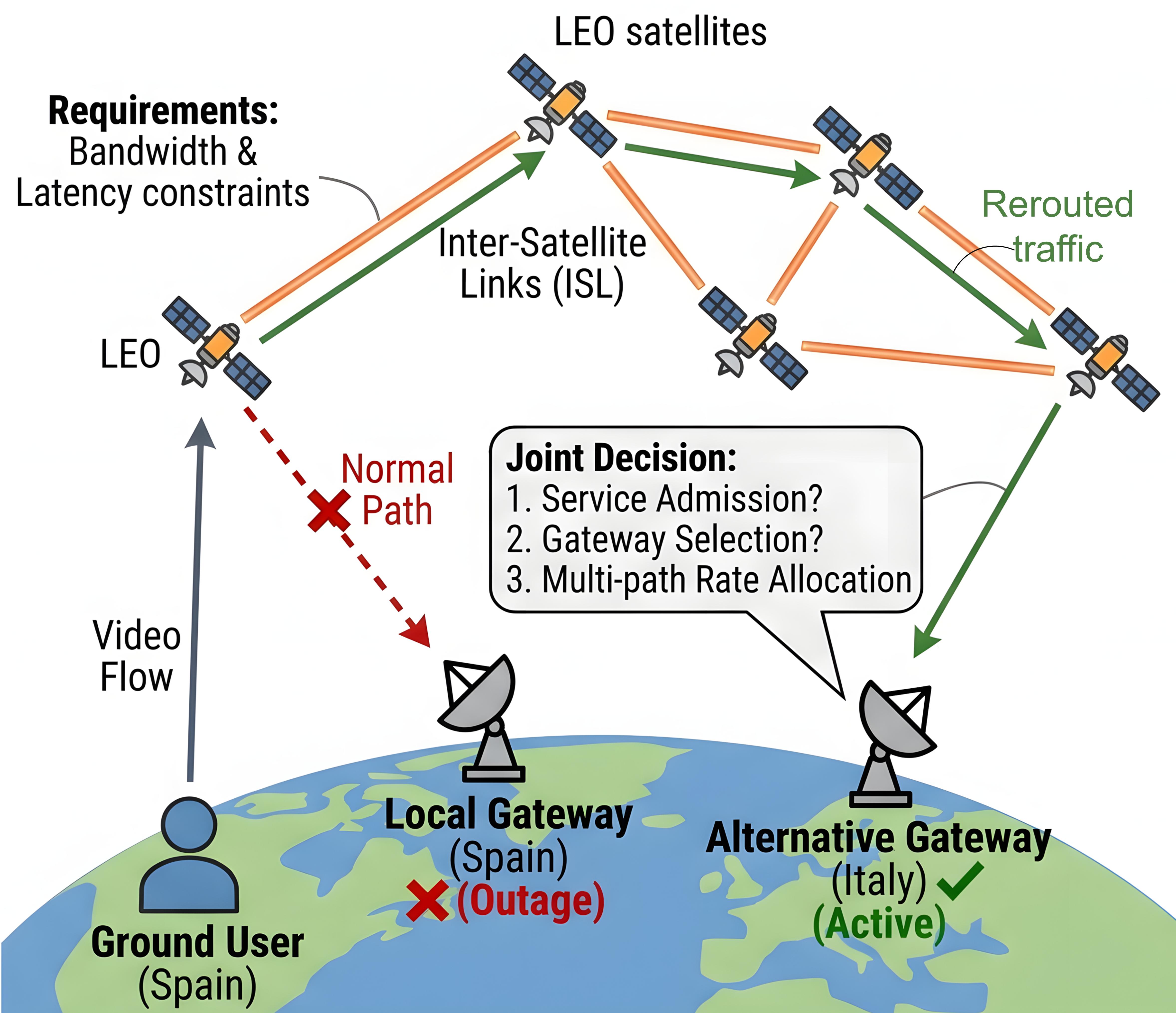}
\caption{Rerouting an emergency video flow through an alternative gateway after a local outage.}
\label{fig:background}
\end{figure}

Fig.~\ref{fig:background} uses an emergency video call to illustrate this detour. To keep the call going, the new route must provide enough bandwidth for the video and keep latency low enough for conversation~\cite{wang2025pudica}. Paths to an operating gateway can differ in propagation delay depending on the ISLs they traverse~\cite{esswein2026propagation}. If no path within the call's delay limit has enough bandwidth on its own, splitting the stream across several eligible paths to the same gateway can meet its required rate. As other flows are diverted from the failed gateway, they may share those ISLs or the same downlink. The bandwidth available to the call then depends on where the other flows leave the constellation and how their traffic is split. This makes flow admission, gateway selection, and per-path rate allocation a joint traffic engineering (TE) problem.

Prior work has studied routing and traffic splitting under link capacity constraints~\cite{zhou2026telgen}. SaTE allocates traffic across precomputed paths~\cite{wu2025sate}, and Dou et al. use load-aware gateway assignment to relieve downlink congestion~\cite{dou2026laga}. IntentOpt shows that network intents and topology sketches can be translated into optimization code~\cite{ahmed2026intentopt}. In multi-gateway satellite TE, a new service guarantee can change the allocation problem itself. If admitted video flows must retain their minimum rates after any single gateway outage, for example, admission in normal operation depends on the routes and capacity available in each outage scenario. A remaining challenge is to turn such guarantees into constraints on admission, gateway selection, and path rates, and generate a program that enforces them.

An engineering specification can state which flows must retain service after an outage, while network data describe the paths and capacity available in each case. Tool-using large language model (LLM) agents such as Codex can read these inputs, write solver code, and refine it using execution feedback. Prior work has applied this approach to mathematical optimization modeling~\cite{ahmaditeshnizi2024optimus,zhang2025orllmagent}. For gateway outage protection, an agent can link normal-operation admission decisions to minimum-rate constraints in each outage scenario and invoke a solver to allocate capacity. Development checks with sufficient and insufficient backup capacity can then test whether the generated program enforces the guarantee.

We propose \emph{ISL-OR-Agent}, which uses an LLM agent to translate service specifications into mathematical optimization models and executable solver programs. The generated program invokes an optimization solver to decide which flows to admit, which gateways to use, and how much bandwidth to allocate to each path. Operators can thus obtain verifiable allocations under a new service specification and recompute them as network conditions and demand change.

\subsection{Contributions}
We make three contributions to autonomous optimization for multi-gateway satellite TE.
\begin{itemize}
\item We formulate multi-gateway TE as a joint optimization of guaranteed-flow admission, egress gateway selection, and per-path rates under propagation delay limits and shared capacity constraints. The formulation captures multipath routing to a common gateway, shared quotas, and gateway outage protection that links admission in normal operation to backup capacity.
\item We develop ISL-OR-Agent, which links each service rule to the sets, variables, or constraints that enforce it and translates solver outputs into per-flow allocation records. Its LLM agent runs executable positive and negative checks derived from the specification and uses the results to refine the model and code before freezing the program.
\item In simulations of 256- and 512-satellite networks built from Starlink orbital elements, ISL-OR-Agent outperforms all evaluated state-of-the-art TE methods in mean weighted guaranteed admission under both candidate-set settings. The same generated program also delivers an optimal allocation in under one second for each of the 54 scalability instances, with up to 384 concurrent flows.
\end{itemize}

\subsection{Organization}
Section~\ref{sec:related} reviews satellite TE and LLM-assisted optimization modeling. Section~\ref{sec:model} formulates the multi-gateway traffic allocation problem. Section~\ref{sec:method} presents the design of ISL-OR-Agent. Section~\ref{sec:evaluation} evaluates communication performance, solver program reuse, and modeling under new service specifications. Section~\ref{sec:conclusion} concludes the paper.

\section{Related Work}
\label{sec:related}
We review TE in LEO satellite networks and LLM-assisted optimization modeling for networks. The former establishes how gateway selection and service requirements shape traffic allocation. The latter studies how those requirements can be translated into executable optimization programs. Table~\ref{tab:related-work} compares how representative methods obtain their models, what they return, and how they evaluate the results.

\begin{table*}[!t]
\caption{Model formulation and validation in traffic engineering and optimization agents.}
\label{tab:related-work}
\centering
\footnotesize
\setlength{\tabcolsep}{5pt}
\renewcommand{\arraystretch}{1.12}
\begin{tabularx}{\textwidth}{@{}>{\raggedright\arraybackslash}p{.16\textwidth}
    >{\raggedright\arraybackslash}p{.275\textwidth}
    >{\raggedright\arraybackslash}p{.195\textwidth}
    >{\raggedright\arraybackslash}X@{}}
\toprule
\textbf{Method} & \textbf{How the model is obtained} & \textbf{Output} & \textbf{What is validated} \\
\midrule
\multicolumn{4}{@{}l@{}}{\textit{LEO TE}}\\
\addlinespace[1pt]
LAGA~\cite{dou2026laga} & Prespecified gateway assignment model & Gateway assignments & Peak downlink utilization and added delay \\
SaTE~\cite{wu2025sate} & Prespecified TE objective & Path rates & Allocation quality and runtime \\
\addlinespace[4pt]
\multicolumn{4}{@{}l@{}}{\textit{Automatic optimization modeling}}\\
\addlinespace[1pt]
OR-LLM-Agent~\cite{zhang2025orllmagent} & Formulation generated from a problem description & Formulation and solver code & Benchmark solve results \\
NEMO~\cite{song2026nemo} & Formulation generated from a problem description & Optimizer and simulator & Execution cross-checks and benchmark results \\
\addlinespace[4pt]
\multicolumn{4}{@{}l@{}}{\textit{Network intent and control}}\\
\addlinespace[1pt]
IntentOpt~\cite{ahmed2026intentopt} & Formulation generated from text and network sketches & Solver code and testbed rules & Benchmark solves and testbed checks \\
STR-Agent~\cite{lu2026stragent} & Routing tools selected from service intent & Routes & Intent accuracy and simulated delay \\
Zhang et al.~\cite{zhang2024satllm} & LLM-generated satellite-to-ground transmission model & Transmission decisions & Simulated transmission performance \\
\midrule
\textbf{ISL-OR-Agent} & Formulation generated from satellite service rules and network data & Reusable solver program and per-flow allocations & Rule checks and independent verification of allocations from frozen programs on unseen instances \\
\bottomrule
\end{tabularx}
\end{table*}

\subsection{Traffic Engineering in LEO Satellite Networks}

Orbital motion changes which satellites can communicate and which gateways they can reach. Hypatia models how these changes affect end-to-end routes and latencies~\cite{kassing2020hypatia}, and Bhattacherjee and Singla show how the design of inter-satellite connectivity shapes path latency and capacity~\cite{bhattacherjee2019topology}. Measurements of the operational Starlink network further show that the service available to concurrent flows varies with access-link reconfiguration and demand~\cite{cech2026starlink}. When several gateways are reachable, routing can shift demand between downlinks. Chen et al. combine gateway assignment with distributed congestion-aware routing~\cite{chen2019multigateway}. Dou et al. use load-aware gateway assignment (LAGA) to reduce peak downlink utilization while bounding the additional propagation delay~\cite{dou2026laga}. The choice of gateway thus determines both where a flow consumes downlink capacity and which ISLs it shares with other traffic.

Once several routes are available, the question is how to allocate their capacity among concurrent flows. Guo et al. find high-capacity routes within a delay bound~\cite{guo2025maxcap}, and Grislain et al. use sequential randomized rounding (SRR) to select one route per flow from the solution of a continuous relaxation~\cite{grislain2026srr}. SaTE uses a learned model to allocate traffic across precomputed paths at low computational latency~\cite{wu2025sate}. For traffic with different quality of service (QoS) requirements, SQ-ROQ coordinates routing, bandwidth allocation, and queue management~\cite{bhattacharjee2026sqroq}, while HAPS uses aggregate quotas to guide the packing of flows at different priority levels~\cite{zhang2026haps}. Under shared capacity, admitting a guaranteed flow commits bandwidth along its paths and at its destination gateway. These commitments tie admission to both path rates and egress selection.

Service protection extends this coupling across operating conditions. TeaVaR allocates wide-area network capacity subject to an availability target~\cite{bogle2019teavar}. In satellite networks, Guo et al. examine how satellite failures affect inter-satellite connectivity and how rerouting helps restore service~\cite{guo2025resilience}. Bhosale et al. assess the capacity a LEO network could offer when terrestrial submarine cables fail~\cite{bhosale2025failover}. A gateway-outage guarantee, for example, makes admission in normal operation depend on the capacity available at surviving gateways.

These studies show how gateway selection, traffic allocation, and service protection can be optimized under specified operating policies. When an operator revises the policy itself, a further question is how the new requirements should enter the formulation. A change in permitted egresses, for example, can alter which flows can be served even on the same network. The revised rule must therefore be reflected in the constraints that link flow admission, gateway choice, and path rates.

\subsection{LLM-Assisted Optimization Modeling for Networks}

Automatic formulation seeks to recover the decisions, objectives, and constraints implied by a problem description. ORLM trains models for optimization formulation with domain-specific data~\cite{huang2025orlm}, and LLMOPT uses instruction tuning to learn both problem formulation and solver code generation~\cite{jiang2025llmopt}. Astorga et al. search over candidate formulations~\cite{astorga2025autoformulation}, and OptiTree retrieves modeling guidance from a hierarchy of problem types~\cite{liu2025optitree}. These approaches establish ways to express requirements in a form that can be implemented and tested with a solver.

Execution feedback can help check whether a formulation has been implemented as intended. Chain-of-Experts coordinates specialist roles to tackle complex operations research problems~\cite{xiao2024coe}. OptiMUS and OR-LLM-Agent connect formulation and code generation with solver execution and debugging~\cite{ahmaditeshnizi2024optimus,zhang2025orllmagent}. OR-R1 uses execution outcomes to guide test-time adaptation~\cite{ding2026orr1}, while NEMO uses discrepancies between an independently generated optimizer and simulator to guide repair~\cite{song2026nemo}. These workflows use the behavior of an executable program to test and refine the formulation.

In network operations, the output also has to be expressed in a form that can be checked against the intended behavior. NetComplete completes partial device configurations to satisfy specified routing policies~\cite{elhassany2018netcomplete}. NetConfEval evaluates LLMs on translating requirements into formal specifications, configurations, and routing logic~\cite{wang2024netconfeval}, while Net-Copilot uses protocol knowledge and search for network configuration synthesis~\cite{wan2026netcopilot}. For intents that require optimization, IntentOpt generates solver code from text and network sketches~\cite{ahmed2026intentopt}. Its testbed example converts a minimum-cost flow solution into OpenFlow rules and checks their behavior. This connects the solver's output to concrete network decisions that can be verified.

For TE, those decisions determine how network resources are shared. LMTE uses a language model to compute path-splitting ratios for a specified wide-area TE objective~\cite{yuan2026lmte}. STR-Agent interprets service requests and selects routing tools in response to service requirements and congestion in a LEO network~\cite{lu2026stragent}. For satellite-to-ground transmission, Zhang et al. use an LLM to formulate the optimization problem and a mixture-of-experts policy to solve it~\cite{zhang2024satllm}. In multi-gateway satellite TE, a formulation also has to capture how individual service requirements interact through shared ISL and downlink capacity.

Work on automatic formulation and network intent provides tools for generating optimization code and checking the decisions it produces. For satellite TE, a complementary test is whether the generated program continues to honor the service specification as the network and traffic inputs change. When the specification itself changes, the corresponding question is whether a newly generated program can implement the revised rules and produce gateway, path, and rate allocations that can be checked independently.

\section{Multi-Gateway Traffic Engineering Model}
\label{sec:model}
A LEO satellite network can deliver a flow through a nearby ground gateway or relay it across the constellation to another gateway. The available routes differ in latency and capacity. An admitted guaranteed flow must receive its agreed minimum rate over paths that meet any specified latency limit. We formulate the joint admission and allocation problem for a network snapshot and show how service rules change the set of feasible allocations.

\subsection{Network Snapshot, Candidate Paths, and Service Requirements}
\label{sec:network-model}
A path starts at a flow's ingress satellite and reaches the ground through a gateway. Its traffic uses capacity on every hop, and the propagation delay includes the final downlink. A directed graph \(\mathcal{G}=(\mathcal{V},\mathcal{A})\) represents the links available in a network snapshot. Its nodes comprise the satellites and a common ground sink. Each gateway \(e\in\mathcal{E}\) has a distinct downlink arc \(a_e\) from its serving satellite to the sink. Arc \(a\) has available capacity \(c_a\) and one-way propagation delay \(\delta_a\).

An admitted guaranteed flow must receive at least its minimum rate. Best-effort flows may receive partial service as capacity permits. Let \(\mathcal{F}\) be the set of flows and \(\mathcal{F}_{\mathrm{g}}\) its guaranteed subset. Each flow \(f\) requests rate \(d_f\). A guaranteed flow also has a minimum rate \(m_f\) satisfying \(0<m_f\le d_f\) and an admission weight \(w_f\).

Let \(\mathcal{P}_{fe}^{0}\) denote the candidate paths from the ingress of flow \(f\) to gateway \(e\). For a flow with a propagation delay limit \(D_f\), a path is eligible only if the sum of the delays of all its links meets that limit.
\begin{equation}
\ell_p=\sum_{a\in p}\delta_a,\qquad
\mathcal{P}_{fe}=\{p\in\mathcal{P}_{fe}^{0}:\ell_p\le D_f\}.
\label{eq:path-eligibility}
\end{equation}
If a flow has no delay limit, all its candidate paths are eligible. A gateway is eligible for flow \(f\) whenever it has at least one eligible path, giving \(\mathcal{E}_f=\{e\in\mathcal{E}:\mathcal{P}_{fe}\ne\varnothing\}\).

\subsection{Admission, Gateway Selection, and Path Rates}
\label{sec:admission-and-allocation}
Several paths can carry a guaranteed flow together even when each alone falls short of its minimum rate. Under the single-egress specification, each served flow chooses one gateway and may split its rate among paths to that gateway.

The binary variables \(z_f\) and \(y_{fe}\) indicate whether guaranteed flow \(f\) is admitted and whether flow \(f\) uses gateway \(e\), respectively. The continuous variable \(x_{fp}\ge 0\) denotes the rate assigned to path \(p\). Summing the rates on paths to the same gateway gives \(t_{fe}=\sum_{p\in\mathcal{P}_{fe}} x_{fp}\). The total rate delivered to flow \(f\) is \(r_f=\sum_{e\in\mathcal{E}_f}t_{fe}\).

For \(e\notin\mathcal{E}_f\), set \(y_{fe}=t_{fe}=0\). At each eligible gateway, \(U_{fe}=\min\{d_f,c_{a_e}\}\) bounds a flow's rate by its demand and the gateway's downlink capacity. Admission, gateway selection, and rates are linked by
\begin{equation}
\begin{aligned}
\sum_{e\in\mathcal{E}_f} y_{fe} &= z_f, && f\in\mathcal{F}_{\mathrm{g}},\\
\sum_{e\in\mathcal{E}_f} y_{fe} &\le 1, && f\in\mathcal{F}\setminus\mathcal{F}_{\mathrm{g}},\\
t_{fe} &\le U_{fe}y_{fe}, && f\in\mathcal{F},\ e\in\mathcal{E}_f,\\
r_f &\le d_f, && f\in\mathcal{F},\\
r_f &\ge m_f z_f, && f\in\mathcal{F}_{\mathrm{g}}.
\end{aligned}
\label{eq:admission-egress-rate}
\end{equation}
The rate bound on \(t_{fe}\) permits traffic only on paths to the selected gateway. An admitted guaranteed flow must reach its minimum rate through that gateway, and a rejected guaranteed flow receives zero. Best-effort flows can use at most one gateway and receive any rate up to their demand, subject to available capacity.

Paths to different gateways can share ISLs. Flows using the same gateway also compete for its downlink capacity. For each arc \(a\), the sum of the rates assigned to all paths that traverse it must satisfy
\begin{equation}
\sum_{f\in\mathcal{F}}\sum_{e\in\mathcal{E}_f}
\sum_{\substack{p\in\mathcal{P}_{fe}\\a\in p}}x_{fp}
\le c_a,\qquad a\in\mathcal{A}.
\label{eq:shared-link-capacity}
\end{equation}
As a result, guaranteed flows that are feasible individually may compete for service on a shared bottleneck.

\subsection{Guaranteed Admission and Delivered Rate}
\label{sec:te-objective}
Under congestion, giving more bandwidth to best-effort traffic can increase total delivery at the expense of a guaranteed flow's minimum rate. We therefore prioritize guaranteed admission, then seek the highest total delivered rate at that level of service.

Let \(W\) denote the sum of the weights of admitted guaranteed flows and \(T\) the total rate delivered to all flows. The lexicographic objective is
\begin{equation}
\begin{gathered}
\operatorname{lex\,max}_{z,y,x}\ (W,T),\\
W=\sum_{f\in\mathcal{F}_{\mathrm{g}}} w_f z_f,\qquad
T=\sum_{f\in\mathcal{F}}r_f.
\end{gathered}
\label{eq:lexicographic-objective}
\end{equation}
We maximize \(W\) over feasible allocations to obtain \(W^\star\), then fix \(W=W^\star\) and maximize \(T\). The second stage can change which guaranteed flows are served as long as their combined weight stays at \(W^\star\). Equations~\eqref{eq:path-eligibility}--\eqref{eq:lexicographic-objective} describe the mixed-integer linear formulation for selectable single-egress service. The same objective order applies to the service specifications below.

\begin{figure*}[!t]
\centering
\includegraphics[width=\textwidth]{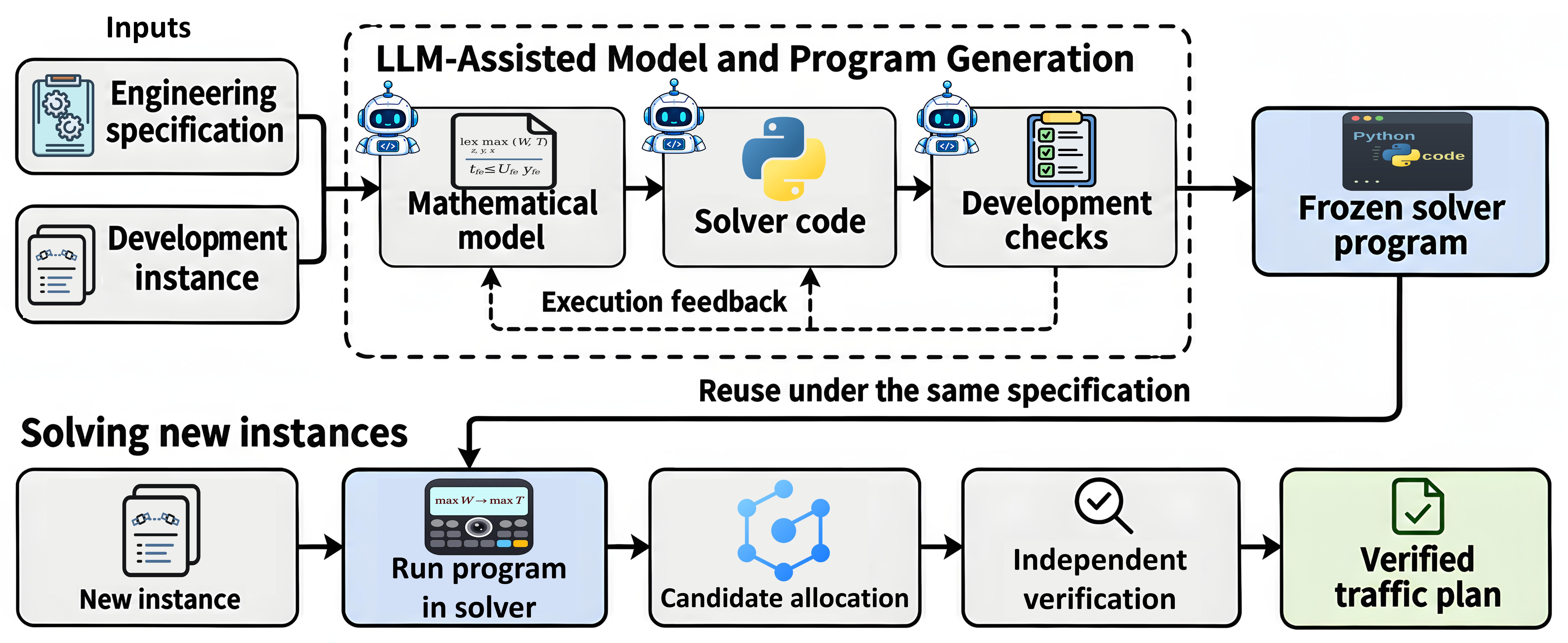}
\caption{ISL-OR-Agent workflow for generating and reusing a solver program.}
\label{fig:framework}
\end{figure*}

\subsection{Formulations for Additional Service Rules}
\label{sec:service-specifications}
An operator can restrict where traffic leaves the constellation, require two gateways to share a flow, or guarantee a minimum rate after a gateway outage. Each policy changes the feasible allocations even on the same network snapshot. Table~\ref{tab:operating-specifications} summarizes the constraints introduced by these policies.

\begin{table}[!t]
\caption{Operating specifications and their effects on the formulation.}
\label{tab:operating-specifications}
\centering
\footnotesize
\setlength{\tabcolsep}{5pt}
\renewcommand{\arraystretch}{1.12}
\renewcommand{\tabularxcolumn}[1]{m{#1}}
\begin{tabularx}{\columnwidth}{@{}>{\raggedright\arraybackslash}m{.38\columnwidth}
    >{\raggedright\arraybackslash}X@{}}
\toprule
\textbf{Operating specification} & \textbf{Model constraints}\\
\midrule
Eligible egresses and best-effort caps & Per-flow egress lists and aggregate best-effort limits per egress\\
\addlinespace[2pt]
Dual egress with shared quotas & Required egress count, minimum share per selected egress, and group quotas\\
\addlinespace[2pt]
Single-gateway outage protection & Normal admissions and primary egresses coupled to scenario-specific allocations\\
\bottomrule
\end{tabularx}
\end{table}

An egress list limits each flow to gateways permitted by the operator. In this case, \(\mathcal{E}_f\) is restricted to gateways on the list that have at least one latency-eligible path. An operator can also limit aggregate best-effort traffic at a gateway to leave capacity for guaranteed flows. With a best-effort cap \(B_e^{\mathrm{be}}\), the rates of such flows must satisfy
\begin{equation}
\sum_{f\in\mathcal{F}\setminus\mathcal{F}_{\mathrm{g}}} t_{fe}
\le B_e^{\mathrm{be}},\qquad e\in\mathcal{E}.
\label{eq:best-effort-caps}
\end{equation}
Both traffic classes still count toward the physical downlink capacity in \eqref{eq:shared-link-capacity}.

For some guaranteed flows, the operator may require two distinct gateways and a minimum share at each. Let \(k_f\in\{1,2\}\) be the required gateway count for admitted guaranteed flow \(f\). When \(k_f=2\), each selected gateway must deliver at least one quarter of the flow's actual total rate. If flows also share a quota, let \(\mathcal{F}_h\) be the set of flows in group \(h\) and let \(B_{he}\) be that group's rate limit at gateway \(e\). The model enforces these requirements through
\begin{equation}
\begin{aligned}
\sum_{e\in\mathcal{E}_f}y_{fe} &= k_f z_f,\\
t_{fe} &\ge \tfrac14\bigl(r_f-d_f(1-y_{fe})\bigr),\\
\sum_{f\in\mathcal{F}_h}t_{fe} &\le B_{he}.
\end{aligned}
\label{eq:dual-egress-quota}
\end{equation}
The first constraint replaces the single-gateway admission condition for guaranteed flows. The second applies to each eligible gateway of a dual-egress guaranteed flow. When \(y_{fe}=1\), it requires that gateway to carry at least \(r_f/4\). The last constraint applies to each specified group and gateway pair. For a two-gateway flow, the rate at each gateway counts toward its own group quota, while the flow contributes to the admission objective once. A group can reach its quota even when the gateway still has spare capacity.

Gateway outage protection makes normal admission depend on what the surviving network can support. A guaranteed flow whose primary gateway fails may have to move to a backup gateway. Flows whose primaries remain available continue to use those gateways, and their traffic still consumes capacity in the outage scenario.

In the normal plan, each served flow uses one permitted primary gateway. Let \(\Omega\) be the set of single-gateway outages to protect against, and let \(e_\omega\) be the unavailable gateway in scenario \(\omega\). The scenario capacities \(c_a^\omega\) are the original capacities with the downlink at \(e_\omega\) set to zero. Let \(z_f^0\) and \(y_{fe}^0\) denote normal admission and gateway selection. In each outage scenario, \(y_{fe}^\omega\), \(x_{fp}^\omega\), and \(r_f^\omega\) denote gateway selection, path rates, and the total delivered rate, respectively. For every \(\omega\in\Omega\), the allocation satisfies
\begin{equation}
\begin{aligned}
\sum_{e\in\mathcal{E}_f} y_{fe}^{\omega} &= z_f^0,\\
m_f z_f^0 \le r_f^\omega &\le d_f z_f^0,\\
y_{fe}^{\omega} &\ge y_{fe}^0,\\
\sum_{f\in\mathcal{F}}\sum_{e\in\mathcal{E}_f}
\sum_{\substack{p\in\mathcal{P}_{fe}\\ a\in p}}x_{fp}^{\omega}
&\le c_a^\omega.
\end{aligned}
\label{eq:outage-protection}
\end{equation}
The first two constraints apply to guaranteed flows. The third applies to those flows at eligible gateways \(e\ne e_\omega\), preserving the primary gateway whenever it survives. The last constraint applies to every arc \(a\in\mathcal{A}\). Path eligibility follows \eqref{eq:path-eligibility}, and the gateway-rate bound in \eqref{eq:admission-egress-rate} uses the scenario capacities. Best-effort flows receive zero rate in outage scenarios. If the specification supplies a recovery list \(\mathcal{R}_f\), we impose \(y_{fe}^\omega\le y_{fe}^{0}\) for eligible gateways \(e\notin\mathcal{R}_f\), so a flow may move only to a permitted recovery gateway.

Flows rerouted in the same outage share the available backup capacity. Flows that reroute in separate outage scenarios can use the same capacity in their respective scenarios. Because both objectives in \eqref{eq:lexicographic-objective} are evaluated on the normal allocation, the capacity available after an outage can limit which flows are admitted in normal operation.

A new network snapshot updates the paths and capacity available for allocation under a given specification. A new service rule can also change the relationships that the model must enforce, such as tying several flows to a shared quota or coupling normal admissions to backup allocations.

\section{ISL-OR-Agent Design}
\label{sec:method}
An engineering specification may allow a flow to split across several paths as long as they lead to the same gateway. To enforce this rule, the solver needs constraints that link the rate on each path to the gateway chosen for the flow. ISL-OR-Agent uses an LLM agent to derive these relationships from the specification, implement them in a solver program, and check the resulting allocations. The generated program can then serve new network and traffic instances under the same specification.

\subsection{Framework and Interfaces}
\label{sec:framework}
Changes in satellite positions and traffic load can alter the gateways and rates available to the same service. ISL-OR-Agent encodes the service rules in a reusable solver program and supplies the current network and traffic data at solve time. Fig.~\ref{fig:framework} shows how the program is generated and reused.

The upper row of Fig.~\ref{fig:framework} starts with an engineering specification and a development instance. The specification defines the service requirements, and the instance supplies candidate paths, link capacities, and traffic demands. Within the dashed box, the LLM agent formulates the mathematical model, writes the solver code, and runs it on the development instance and targeted rule checks. Execution feedback guides revisions to the model or code. Once the development checks pass, the agent freezes the program for reuse.

The frozen program connects the two rows of Fig.~\ref{fig:framework}. For a new instance under the same specification, it constructs the variables and constraints, invokes a mathematical optimization solver, and exports each flow's admission status, selected paths, and allocated rates. An independent verifier uses the instance data and candidate allocation to recompute delivered rates and link loads, then checks the network constraints and service rules. The allocation is delivered once it passes verification.

Both stages use the same data contract \(\mathcal{C}\), which defines the instance fields and the allocation format. Given the operating specification \(\sigma\) and development instance \(I_0\), the modeling stage produces
\begin{equation}
(\mathcal{M}_\sigma,\Pi_\sigma,Y_0)
=\operatorname{Agent}(\mathcal{C},\sigma,I_0;\mathcal{T}).
\label{eq:agent-interface}
\end{equation}
Here \(\operatorname{Agent}\) denotes the LLM agent used in the modeling stage, with tools \(\mathcal{T}\) for reading and writing files and running code. Its outputs are the documented formulation \(\mathcal{M}_\sigma\), the frozen solver program \(\Pi_\sigma\), and the allocation \(Y_0\) for the development instance. Subsequent instances \(I\) are passed to \(\Pi_\sigma\) through the same data contract.

\subsection{From Engineering Specifications to Solver Programs}
\label{sec:executable-model-generation}
\begin{figure}[!t]
\centering
\includegraphics[width=\columnwidth]{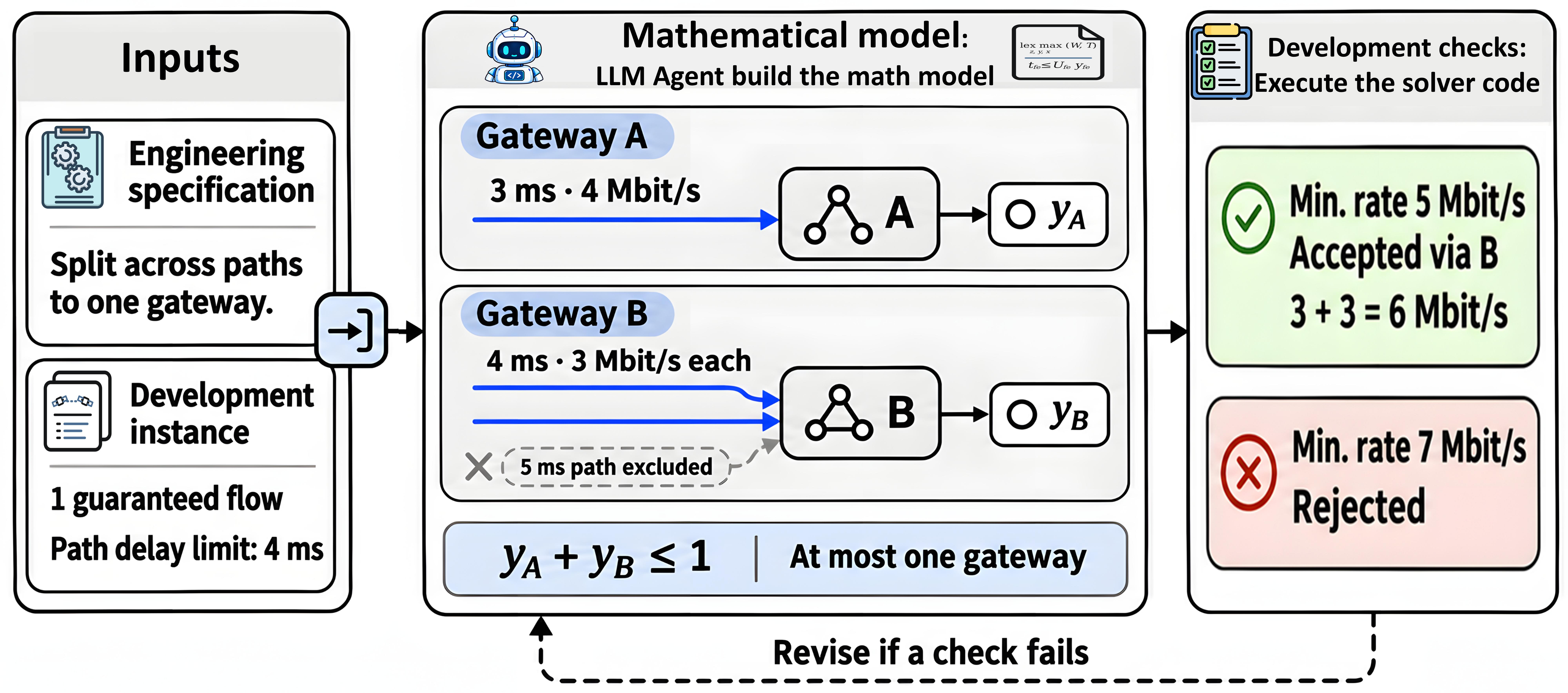}
\caption{Model generation and development checks for the single-egress rule.}
\label{fig:model-generation}
\end{figure}

A single-egress rule applies to the flow as a whole. To enforce it, the LLM agent must determine which path rates can be combined. Fig.~\ref{fig:model-generation} traces this step from the stated rule to an executable check for one guaranteed flow.

Following a tool-assisted optimization modeling workflow~\cite{zhang2025orllmagent}, the agent reads the engineering specification and public development instance with file tools and inspects the reported gateways, delays, and capacities. The flow in Fig.~\ref{fig:model-generation} has a delay limit of 4~ms, so \eqref{eq:path-eligibility} excludes a 5~ms path to gateway \(B\). The agent groups the remaining paths by gateway and associates one binary selector with each group. Let \(p_A\) be the remaining path to \(A\), and \(p_{B1}\) and \(p_{B2}\) the paths to \(B\). The model uses
\begin{equation}
\begin{gathered}
t_{fA}=x_{fp_A},\qquad t_{fB}=x_{fp_{B1}}+x_{fp_{B2}},\\
y_{fA}+y_{fB}\le 1,\qquad
m_f y_{fe}\le t_{fe}\le U_{fe}y_{fe},
\end{gathered}
\label{eq:egress-rule-check}
\end{equation}
where the rate bounds apply to \(e\in\{A,B\}\). In this implementation, selecting a gateway admits the guaranteed flow. The paths to that gateway must collectively meet the minimum rate, and the rate through the other gateway is zero.

The agent documents how the rule maps to the variables and constraints, then implements the formulation in code. The program accounts for shared link capacity according to \eqref{eq:shared-link-capacity}. After solving, it writes each positive path rate with its original path identifier.

For the two checks on the right of Fig.~\ref{fig:model-generation}, the agent runs the same code and varies only the minimum rate. At 5~Mbit/s, the path to \(A\) can provide at most 4~Mbit/s, so the program selects \(B\) and delivers 6~Mbit/s across its two paths. This confirms that paths to the same gateway can carry the flow together. The two gateway groups can deliver 10~Mbit/s in aggregate. With a 7~Mbit/s minimum, the program rejects the flow because neither gateway can meet the requirement on its own. If a check fails, the agent inspects the solver status and exported path rates, revises the model or code, and reruns the checks.
Prompt~\ref{prompt:model-generation} summarizes the instructions for mapping rules to model elements, designing executable checks, and delivering a program with an allocation for the development instance.

\begin{modelgenerationprompt}[label=prompt:model-generation]
Read the engineering specification and the public development instance. Map each operating rule to the variables, constraints, or sets that enforce it. Write a reusable program that calls an optimization solver, solves the objectives in order, and exports the selected paths and their rates.
\par
Design and run executable positive and negative checks derived from the public specification. Use the results to check or revise the model and program.
\par
Deliver the formulation, the program, and the allocation computed for the development instance.
\end{modelgenerationprompt}

\subsection{Time-Bounded Optimization and Allocation Verification}
\label{sec:time-bounded-optimization}
The throughput stage can reach its time limit before improving the allocation found in the admission stage. The generated single-egress program therefore saves a checked allocation after optimizing admission and retains it while optimizing delivered rate. Algorithm~\ref{alg:two-stage-optimization} shows how the program selects which allocation to return.

\begin{algorithm}[!t]
\caption{Two-Stage Optimization}
\label{alg:two-stage-optimization}
\begin{algorithmic}[1]
\STATE \textbf{Input:} instance \(I\), operating specification \(\sigma\), and solver time limits.
\STATE Instantiate the optimization model for \(I\) under \(\sigma\).
\STATE Maximize the guaranteed admission weight \(W\) within the first-stage time limit.
\STATE Save a checked feasible allocation \(Y_1\), using the zero allocation as a fallback.
\STATE Set \(W_1\) to the admission weight of \(Y_1\).
\STATE Fix \(W=W_1\) and maximize the total delivered rate \(T\) within the second-stage time limit.
\IF{a second-stage candidate \(Y_2\) is available}
    \STATE Check \(Y_2\) for feasibility and compute its objective values.
    \IF{\(Y_2\) is feasible, has weight \(W_1\), and delivers at least as much as \(Y_1\)}
        \STATE \(Y_1\gets Y_2\).
    \ENDIF
\ENDIF
\STATE \textbf{Output:} saved allocation \(Y_1\), solver status, and available objective bounds.
\end{algorithmic}
\end{algorithm}

The weight \(W_1\) comes from the saved allocation. The solver's status and bounds can establish whether it equals the optimum \(W^\star\) in \eqref{eq:lexicographic-objective}. Once the first-stage optimum is certified, the second-stage bound can establish whether the allocation is lexicographically optimal.

The independent verifier uses the exported path identifiers to recover the corresponding links from the input. For each flow \(f\), let \(\mathcal{U}_f\) denote its output pairs \((p,v)\) of path and allocated rate. The verifier recomputes the delivered rate \(\widehat r_f\) and the load \(\widehat L_a\) on link \(a\) as
\begin{equation}
\widehat r_f=\sum_{(p,v)\in\mathcal{U}_f}v,\qquad
\widehat L_a=\sum_{f\in\mathcal{F}}\sum_{\substack{(p,v)\in\mathcal{U}_f\\ a\in p}}v.
\label{eq:allocation-audit}
\end{equation}
It checks link capacities, guaranteed minimum rates, gateway selection, and per-path delays. For outage protection, it checks the normal and contingency allocations and confirms that admitted guaranteed flows retain service as specified. It also recomputes the guaranteed admission weight and total delivered rate from the allocation for comparing verified plans.

\subsection{Program Reuse and Modeling for New Specifications}
\label{sec:program-reuse}
\begin{figure}[!t]
\centering
\includegraphics[width=\columnwidth]{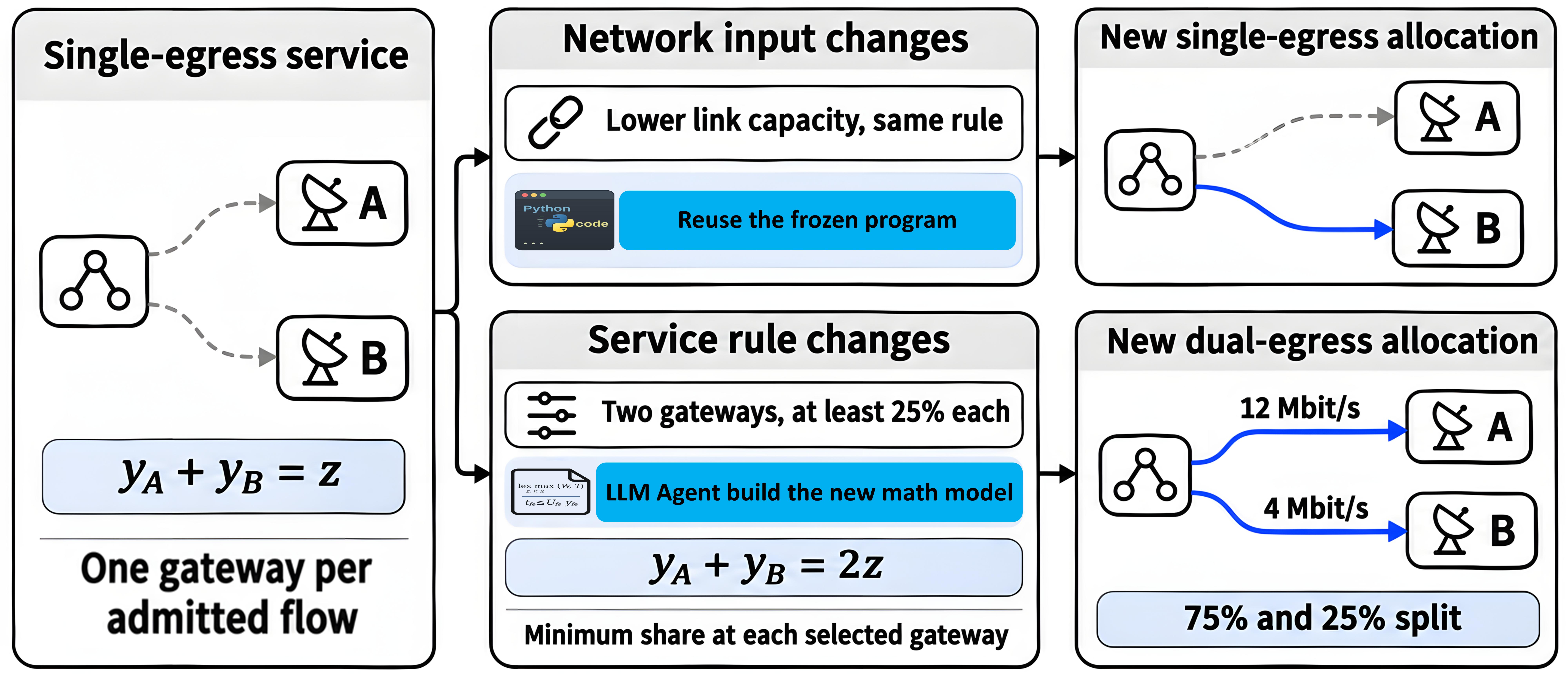}
\caption{Program reuse and model generation after network and service changes.}
\label{fig:program-reuse}
\end{figure}

A decrease in link capacity may force a flow to use another gateway under the existing single-egress rule. A requirement to use two gateways changes the service policy itself. Fig.~\ref{fig:program-reuse} uses these changes to illustrate when ISL-OR-Agent reuses a program and when it builds a new one.

In the upper branch of Fig.~\ref{fig:program-reuse}, a link loses capacity and the service remains single-egress. The frozen program \(\Pi_\sigma\) constructs the model for the updated instance \(I'\) and solves for \(Y'=\Pi_\sigma(I')\). The resulting allocation uses only gateway \(B\). The same program can handle changes in candidate paths, gateway counts, and traffic load under the same specification.

In the lower branch, an admitted dual-egress flow must use two gateways, each carrying at least a quarter of its actual delivered rate. The LLM agent reads the new specification and development instance and generates a model and solver program for this policy. In the illustrated case, the generated program enforces the gateway count and minimum shares through
\begin{equation}
\begin{aligned}
\sum_{e\in\mathcal{E}_f}y_{fe}&=2z_f,\\
4t_{fe}&\ge r_f-d_f(z_f-y_{fe}),\qquad e\in\mathcal{E}_f.
\end{aligned}
\label{eq:dual-egress-generation}
\end{equation}
For an admitted flow and a selected gateway, \(z_f=y_{fe}=1\), so that gateway must carry at least \(r_f/4\). Increasing delivery at one gateway raises the minimum rate required at the other because the share is based on total actual delivery.

The agent checks this dependence in a dual-egress development case. In the allocation at the lower right of Fig.~\ref{fig:program-reuse}, gateways \(A\) and \(B\) deliver 12 and 4~Mbit/s, respectively, placing \(B\) exactly at its required share. The agent then changes the exported rate at \(A\) to 13~Mbit/s while keeping \(B\)'s rate at 4~Mbit/s. The checker recomputes the minimum at \(B\) as 4.25~Mbit/s and rejects the modified allocation.

After the development checks pass, the new program can be frozen and reused on later instances under the new specification. Algorithm~\ref{alg:isl-or-agent-workflow} brings the two branches together. The availability of a frozen program for \(\sigma\) determines whether a new modeling session is needed. In either branch, the allocation is checked independently against the current instance and service rules before delivery.

\begin{algorithm}[!t]
\caption{ISL-OR-Agent Workflow}
\label{alg:isl-or-agent-workflow}
\begin{algorithmic}[1]
\STATE \textbf{Input:} data contract \(\mathcal{C}\), specification \(\sigma\), target instance \(I\), time budgets, and either frozen \(\Pi_\sigma\) or development inputs \((I_0,\mathcal{T})\).
\IF{no frozen program is available for \(\sigma\)}
    \STATE Generate \(\mathcal{M}_\sigma\), \(\Pi_\sigma\), and positive and negative rule checks from the specification.
    \STATE Solve \(I_0\) and run the checks, revising the model or code with execution feedback within the generation budget.
    \IF{the development run and rule checks do not both pass}
        \STATE \textbf{return} generation failure.
    \ENDIF
    \STATE Save \(Y_0\) and freeze \(\Pi_\sigma\).
\ENDIF
\STATE Set \(Y\gets Y_0\) if \(Y_0\) was computed for \(I\) in this run. Otherwise, run \(\Pi_\sigma\) on \(I\) within the solve budget to obtain \(Y\).
\IF{\(Y\) is missing or fails independent verification against \(\sigma\) and \(I\)}
    \STATE \textbf{return} no verified allocation.
\ENDIF
\STATE \textbf{Output:} verified \(Y\) and \((\mathcal{M}_\sigma,\Pi_\sigma,Y_0)\) if newly generated.
\end{algorithmic}
\end{algorithm}

\section{Evaluation}
\label{sec:evaluation}

\subsection{Experimental Setup}
\label{sec:setup}
We evaluate how traffic already in the constellation is admitted, routed, and downlinked within a planning window. Satellite positions determine ground visibility, inter-satellite connectivity, and propagation delay. We use public orbital data to construct regional network snapshots~\cite{ronchetti2026regular,kassing2020hypatia}. Each instance pairs a fixed topology and precomputed candidate paths with a generated traffic matrix~\cite{wu2025sate}. Varying capacity, demand, or the service specification allows us to examine how these changes affect feasible allocations.

\subsubsection{Satellite Network and Link Construction}
\label{sec:satellite-network}
We select operational V2 Mini satellites from Starlink orbital elements and the associated catalog, then propagate their positions to the selected times using Simplified General Perturbations~4 (SGP4)~\cite{ronchetti2026regular}. For each region, we choose the satellites closest in angular distance to its anchor. Among potential ISLs that meet the range and Earth-clearance requirements, we prioritize shorter links to connect the subnet and then add links subject to the terminal limit. Each satellite can maintain up to three active ISLs, consistent with the reported number of laser terminals on V2 Mini satellites~\cite{spacex2025progress}.

We assign each representative ground site to the closest eligible access satellite, with a distinct satellite for each site. Table~\ref{tab:satellite-network} lists the effective bandwidth available on ISLs and downlinks. We compute each path's one-way propagation delay from the distances of its ISLs and its final downlink at the speed of light.

\begin{table}[!t]
\caption{Satellite and gateway network settings.}
\label{tab:satellite-network}
\centering
\footnotesize
\setlength{\tabcolsep}{4pt}
\renewcommand{\arraystretch}{1.12}
\newcommand{\networkvalue}[1]{%
  \multicolumn{2}{>{\raggedright\arraybackslash}p{\dimexpr.62\columnwidth-2\tabcolsep\relax}@{}}{#1}}
\begin{tabular}{@{}>{\raggedright\arraybackslash}p{.38\columnwidth}%
  *{2}{>{\raggedleft\arraybackslash}p{\dimexpr.31\columnwidth-2\tabcolsep\relax}}@{}}
\toprule
\textbf{Network setting} & \networkvalue{\textbf{Configuration}}\\
\midrule
Orbital data & \networkvalue{Starlink orbital elements and satellite catalog}\\
Altitude and inclination & \networkvalue{460--490~km, \(52.7^\circ\)--\(53.6^\circ\)}\\
Regional anchors & \networkvalue{Western North America, Western Europe, East Asia}\\
Snapshots (UTC) & \networkvalue{March 6, 2026, at 03:00, 03:27, and 04:00}\\
ISL eligibility & \networkvalue{Range \(\le 1{,}250\)~km, Earth clearance \(\ge 80\)~km}\\
ISL degree & \networkvalue{At most 3 active links per satellite}\\
Gateway access & \networkvalue{3 sites with distinct access satellites, each with \(\ge 2\) ISLs and elevation \(\ge 30^\circ\)}\\
ISL capacity (Mbit/s) & \networkvalue{240, 280, 320, 360, or 400 per directed link}\\
Downlink capacity (Mbit/s) & \networkvalue{340, 390, and 450 across the three gateways}\\
\midrule
\textbf{Generated subnets} & \textbf{256 satellites} & \textbf{512 satellites}\\
\cmidrule(l){2-3}
Network snapshots & 9 & 9\\
Physical ISLs & 374--379 & 749--759\\
\addlinespace[2pt]
\multicolumn{3}{@{}l@{}}{\textit{Shortest-path propagation delay (ms)}}\\
\hspace{.6em}Median & 8.65 & 9.54\\
\hspace{.6em}95th percentile & 20.39 & 29.70\\
\bottomrule
\end{tabular}
\end{table}

All 18 subnets are connected. The delay statistics in Table~\ref{tab:satellite-network} are computed over the shortest propagation paths from the flows in the performance evaluation to the ground, including the downlink. The 512-satellite subnets cover a larger area and have longer propagation delays for some ingress-to-gateway paths.

\subsubsection{Traffic and Allocation Task}
\label{sec:traffic-workload}
Each communication performance instance contains 96 concurrent flows. To generate a traffic matrix, we designate one gateway as the hotspot. We rank candidate ingress satellites by shortest propagation delay to that gateway's access satellite, sample 56 of the closest 64, and draw the remaining 40 from the other unused ingress candidates. Each flow has up to six candidate paths to each gateway. The candidate sets prioritize short propagation paths and include, when available, an alternative that avoids the directed ISLs on the shortest path. Guaranteed flows can use only paths that meet their delay limits.

Table~\ref{tab:traffic-settings} summarizes the traffic classes and load settings. The shortest-path propagation delay from flow \(f\)'s ingress to the ground is \(\tau_f^{\min}\). We set the three load levels by the ratio of offered demand to total downlink capacity. Minimum guaranteed load uses the sum of guaranteed flows' minimum rates and the same denominator. Every topology is evaluated at all three levels with two traffic seeds, yielding 108 performance instances across the 18 topologies.

\begin{table}[!t]
\caption{Traffic classes and load settings.}
\label{tab:traffic-settings}
\centering
\footnotesize
\setlength{\tabcolsep}{3.5pt}
\renewcommand{\arraystretch}{1.16}
\begin{tabularx}{\columnwidth}{@{}>{\raggedright\arraybackslash}Xrrr@{}}
\toprule
\multirow{2}{*}{\textbf{Traffic class}} & \multicolumn{2}{c}{\textbf{Guaranteed}} &
\multicolumn{1}{c@{}}{\multirow{2}{*}{\textbf{Best effort}}}\\
\cmidrule(lr){2-3}
 & \multicolumn{1}{c}{\textbf{Tight delay}} & \multicolumn{1}{c}{\textbf{Loose delay}} & \\
\midrule
Flows per instance & 24 & 24 & 48\\
Min. rate (\% of demand) & 75, 80, or 85 & 75, 80, or 85 & \textemdash\\
Admission weight & 1--3 & 1--3 & \textemdash\\
Delay limit & \(1.10\tau_f^{\min}+1\,\mathrm{ms}\) & \(1.45\tau_f^{\min}+4\,\mathrm{ms}\) & \textemdash\\
\(\ge 2\) eligible egresses (\%) & 27.4 & 95.3 & 100.0\\
\midrule
\textbf{Load level} & \multicolumn{1}{c}{\textbf{Light}} & \multicolumn{1}{c}{\textbf{Medium}} &
\multicolumn{1}{c@{}}{\textbf{Heavy}}\\
\midrule
Offered load & \(0.8\times\) & \(1.2\times\) & \(1.6\times\)\\
Offered demand (Mbit/s) & 944 & 1,416 & 1,888\\
Min. guaranteed load (\%) & 37.7--40.6 & 56.5--60.9 & 95.9--99.5\\
Instances with overload & 29/36 & 36/36 & 36/36\\
\bottomrule
\end{tabularx}
\end{table}

Assigning each flow to its lowest-delay gateway would overload at least one gateway in 29 of the 36 light-load instances. At high load, the total required minimum rate of guaranteed traffic approaches the entire subnet's downlink capacity. Even on the same network, only 27.4\% of tight-delay flows have at least two eligible gateways, compared with 95.3\% of loose-delay flows. Thus, an allocation under selectable single-egress service must account for which flows can use an alternative gateway, which guarantees to admit, and how to split traffic among paths to the selected gateway.

\begin{table*}[!t]
\caption{Communication performance across satellite-network sizes and loads.}
\label{tab:communication-performance}
\centering
\footnotesize
\setlength{\tabcolsep}{2.5pt}
\renewcommand{\arraystretch}{1.08}
\begin{tabular*}{\textwidth}{@{\extracolsep{\fill}}lccr*{8}{r}@{}}
\toprule
\multirow{2}{*}{\textbf{Metric}} & \multirow{2}{*}{\textbf{Satellites}} &
\multirow{2}{*}{\textbf{Load}} & \multirow{2}{*}{\textbf{Cases}} &
\multicolumn{7}{c}{\textit{State-of-the-art TE methods}} & \\
\cmidrule(lr){5-11}
& & & & \textbf{LAGA} & \textbf{SRR} & \textbf{POP} & \textbf{SQ-ROQ} & \textbf{HAPS} &
\textbf{MCPS} & \textbf{SaTE} & \textbf{ISL-OR}\\
\midrule
\multicolumn{12}{@{}l}{\textit{(a) Full candidate sets (108 instances)}}\\
\addlinespace[1pt]
\multirow{6}{*}{\shortstack[l]{Weighted guaranteed\\admission (\%)}} & \multirow{3}{*}{256} & \(0.8\times\) & 18 & \textbf{100.00} & \textbf{100.00} & \textbf{100.00} & \textbf{100.00} & \textbf{100.00} & \textbf{100.00} & \textemdash & \textbf{100.00}\\
 &  & \(1.2\times\) & 18 & 99.34 & \textbf{99.73} & 99.62 & 99.40 & \textbf{99.73} & 98.63 & \textemdash & \textbf{99.73}\\
 &  & \(1.6\times\) & 18 & 93.07 & 95.55 & 93.96 & 94.52 & 94.72 & 91.84 & \textemdash & \textbf{96.09}\\
\addlinespace[2pt]
 & \multirow{3}{*}{512} & \(0.8\times\) & 18 & \textbf{100.00} & \textbf{100.00} & \textbf{100.00} & \textbf{100.00} & \textbf{100.00} & \textbf{100.00} & \textemdash & \textbf{100.00}\\
 &  & \(1.2\times\) & 18 & 99.81 & \textbf{100.00} & \textbf{100.00} & 99.94 & \textbf{100.00} & 99.33 & \textemdash & \textbf{100.00}\\
 &  & \(1.6\times\) & 18 & 93.94 & 97.00 & 95.71 & 95.51 & 96.77 & 92.51 & \textemdash & \textbf{97.47}\\
\cmidrule(lr){2-12}
 & \multicolumn{2}{l}{Overall mean} & 108 & 97.69 & 98.71 & 98.21 & 98.23 & 98.54 & 97.05 & \textemdash & \textbf{98.88}\\
\addlinespace[3pt]
\multirow{6}{*}{\shortstack[l]{Total demand\\served (\%)}} & \multirow{3}{*}{256} & \(0.8\times\) & 18 & 98.77 & \textbf{99.97} & 99.77 & 98.41 & 99.89 & 95.66 & \textemdash & \textbf{99.97}\\
 &  & \(1.2\times\) & 18 & 80.59 & \textbf{81.00} & 80.87 & 80.36 & 80.96 & 80.66 & \textemdash & \textbf{81.00}\\
 &  & \(1.6\times\) & 18 & 60.86 & \textbf{61.27} & 61.19 & 60.79 & 61.25 & 61.03 & \textemdash & \textbf{61.27}\\
\addlinespace[2pt]
 & \multirow{3}{*}{512} & \(0.8\times\) & 18 & 99.43 & \textbf{100.00} & 99.89 & 98.62 & 99.75 & 95.33 & \textemdash & \textbf{100.00}\\
 &  & \(1.2\times\) & 18 & 80.40 & \textbf{80.65} & \textbf{80.65} & 80.20 & \textbf{80.65} & 80.64 & \textemdash & \textbf{80.65}\\
 &  & \(1.6\times\) & 18 & 61.10 & 61.26 & 61.10 & 60.99 & 61.21 & 61.04 & \textemdash & \textbf{61.27}\\
\cmidrule(lr){2-12}
 & \multicolumn{2}{l}{Overall mean} & 108 & 80.19 & \textbf{80.69} & 80.58 & 79.89 & 80.62 & 79.06 & \textemdash & \textbf{80.69}\\
\midrule
\multicolumn{12}{@{}l}{\textit{(b) Shared candidate sets capped at five paths per flow (36 paired instances)}}\\
\addlinespace[1pt]
\multirow{2}{*}{\shortstack[l]{Weighted guaranteed\\admission (\%)}} & 256 & All & 18 & 97.74 & 98.68 & 98.09 & 98.46 & 98.55 & 97.64 & 96.54 & \textbf{98.86}\\
 & 512 & All & 18 & 97.60 & 98.79 & 98.09 & 98.50 & 98.44 & 96.95 & 96.31 & \textbf{98.97}\\
\cmidrule(lr){2-12}
 & \multicolumn{2}{l}{Overall mean} & 36 & 97.67 & 98.73 & 98.09 & 98.48 & 98.50 & 97.29 & 96.42 & \textbf{98.92}\\
\addlinespace[3pt]
\multirow{2}{*}{\shortstack[l]{Total demand\\served (\%)}} & 256 & All & 18 & 78.94 & 80.52 & 80.18 & 79.72 & 80.35 & 77.93 & 75.32 & \textbf{80.54}\\
 & 512 & All & 18 & 79.30 & \textbf{80.79} & 80.68 & 80.12 & 80.62 & 78.35 & 75.17 & \textbf{80.79}\\
\cmidrule(lr){2-12}
 & \multicolumn{2}{l}{Overall mean} & 36 & 79.12 & 80.65 & 80.43 & 79.92 & 80.49 & 78.14 & 75.24 & \textbf{80.66}\\
\bottomrule
\end{tabular*}
\end{table*}

\subsubsection{Baselines and Implementation}
\label{sec:baselines}
The communication performance and concurrency experiments use the same frozen ISL-OR-Agent program generated during development. Within a comparison group, methods receive the same network, traffic, and candidate paths and operate under the selectable single-egress specification. Each baseline retains its core decision mechanism, with any capacity repair performed within the selected gateway's paths.

LAGA selects gateways to minimize the projected peak downlink utilization~\cite{dou2026laga}. Maximum-Capacity Path Selection (MCPS) follows Guo et al.'s approach to finding high-capacity paths under a delay limit~\cite{guo2025maxcap}. Our implementation ranks eligible paths by their residual bottleneck capacity and chooses a gateway according to the rate it can deliver.

SRR repeatedly solves a continuous relaxation and uses its per-gateway rates to fix gateway choices in randomized batches~\cite{grislain2026srr}. Partitioned Optimization Problems (POP) partitions flows into subproblems with separate capacity shares, then combines their gateway choices and reallocates rates using the remaining network capacity~\cite{narayanan2021pop}. HAPS allocates aggregate quotas across service classes and then packs guaranteed flows by priority according to their minimum rates~\cite{zhang2026haps}.

The flow-level adaptation of SQ-ROQ uses Monte Carlo tree search to choose an eligible gateway or reject a flow, then incrementally allocates bandwidth along candidate paths~\cite{bhattacharjee2026sqroq}. SaTE predicts path rates using the public Starlink-500 ISL weights. To enforce single-egress service, we aggregate the predictions by gateway, select one gateway, and reallocate rates subject to capacity and service requirements. All comparisons with SaTE use common candidate sets capped at five paths per flow~\cite{wu2025sate}.

For autonomous modeling, we use COPT adaptations of OR-LLM-Agent, NEMO, and OptiTree. OR-LLM-Agent separates formulation, solver programming, and execution-based debugging~\cite{zhang2025orllmagent}. NEMO generates a simulator and an optimizer independently and uses simulator feedback to repair the optimizer~\cite{song2026nemo}. OptiTree searches the authors' published modeling tree for a template to guide solver code generation~\cite{liu2025optitree}. For each task, the workflows share the engineering specification, development instance, and output interface. They use Codex with GPT-6.2-Sol at medium reasoning effort and a 600~s modeling budget.

All mathematical optimization runs use single-threaded Cardinal Optimizer (COPT)~8.0.7~\cite{ge2023copt}. The communication performance and concurrency experiments allow 40~s per instance, including process startup, input processing, inference, model construction, solver execution, and capacity repair as applicable. Each frozen-program run also has a 40~s limit. An independent verifier checks link capacities, path propagation delays, and service rules. A separate reference model provides optimality certificates or bounds for the two objectives. Initial delivery and program reuse pass the autonomous modeling evaluation only when their allocations meet the reference objectives for the corresponding specification.

\subsubsection{Evaluation Metrics}
\label{sec:metrics}
Weighted guaranteed admission \(Q\) measures the fraction of guaranteed weight served at the required minimum rate. The demand satisfaction ratio \(R\) measures the fraction of total requested bandwidth delivered. For each instance, the verifier recomputes admitted weight \(W\) and delivered rate \(T\) from the exported flow allocations. The metrics are
\begin{equation}
Q=\frac{W}{\sum_{f\in\mathcal{F}_{\mathrm{g}}}w_f},
\qquad
R=\frac{T}{\sum_{f\in\mathcal{F}}d_f}.
\label{eq:traffic-performance-metrics}
\end{equation}
We report both metrics as percentages averaged over instances. An instance without a timely verified allocation contributes zero to both means.

We also check whether each verified allocation matches the reference optimum. The reference model maximizes the admitted weight to obtain \(W^\star\), then maximizes delivered rate at that weight to obtain \(T^\star\). An allocation matches both certified optima if the reference has proved both objectives and the allocation satisfies \(W=W^\star\) and \(\lvert T-T^\star\rvert\le 10^{-4}\,\mathrm{Mbit/s}\).

For the concurrency experiment, we report the 95th percentile (P95) of allocation time using the nearest-rank definition. For \(n\) scheduled instances, we take the \(\lceil 0.95n\rceil\)-th smallest time among verified allocations returned within the budget. If confirmed timeouts make it impossible to reach this rank within the budget, P95 is reported as exceeding the budget. If other invalid results leave the rank undetermined, P95 is reported as unavailable.

\subsection{Communication Performance under a Common Specification}
\label{sec:communication-performance}
We test whether the solver program generated by ISL-OR-Agent delivers high-quality allocations across network sizes and traffic loads. All methods follow the same selectable single-egress specification, allowing us to compare guaranteed admission and bandwidth delivery directly.

We run a single frozen program and six TE baselines on 108 instances spanning two network sizes and three load levels, with full candidate path sets. To include SaTE, we rerun all methods on 36 of these instances from a common orbital epoch. This comparison uses up to five candidate paths per flow and preserves a shortest eligible path to each eligible gateway. Table~\ref{tab:communication-performance}(a) groups the full-set results by size and load, and Table~\ref{tab:communication-performance}(b) groups the five-path results by size. Both panels report weighted guaranteed admission and total demand served, with ISL-OR denoting ISL-OR-Agent. 

With full candidate sets, ISL-OR-Agent achieves the highest mean weighted guaranteed admission at 98.88\%, compared with 98.71\% for the strongest baseline, SRR. Both methods serve about 80.69\% of total demand, so the overall gain comes primarily from admitting more guaranteed traffic. The generated program matches the independently certified optima for both objectives in all 108 instances.

The admission gains are concentrated at high load. At light load, all methods admit the full guaranteed weight. At \(1.6\times\) the downlink capacity, ISL-OR-Agent improves on SRR's weighted guaranteed admission by 0.54 and 0.47~percentage points on the 256- and 512-satellite networks, respectively. On the larger network, the two methods serve 61.27\% and 61.26\% of demand, respectively.

With the shared five-path sets, ISL-OR-Agent achieves 98.92\% weighted guaranteed admission, compared with 96.42\% for the single-egress adaptation of SaTE. It also serves 5.42~percentage points more of the total demand. SRR remains the closest baseline on both metrics. ISL-OR-Agent delivers the best overall communication performance across the tested single-egress scenarios.

\subsection{Autonomous Modeling and Program Reuse}
\label{sec:autonomous-modeling-evaluation}
We test whether ISL-OR-Agent can generate a solver program from an engineering specification and reuse it as network and traffic conditions change. Each workflow runs five independent modeling sessions for each of three specifications covering fixed egress, selectable single egress, and multiple egresses. We freeze the programs at submission and evaluate them on five hidden rule cases and three held-out inputs that vary traffic load, orbital snapshot, or subnet size.
Table~\ref{tab:construction-reuse} reports how many sessions pass each check. A complete pass requires successful initial delivery, all five rule checks, and reuse on all three held-out inputs.

\begin{table}[!t]
\caption{Model delivery and reuse on unseen instances.}
\label{tab:construction-reuse}
\centering
\footnotesize
\setlength{\tabcolsep}{3pt}
\renewcommand{\arraystretch}{1.15}
\begin{tabularx}{\columnwidth}{@{}>{\raggedright\arraybackslash}Xcccc@{}}
\toprule
\textbf{Evaluation} & \textbf{OR-LLM-Agent} & \textbf{NEMO} & \textbf{OptiTree} & \textbf{ISL-OR-Agent}\\
\midrule
Initial delivery & 15/15 & 15/15 & 15/15 & 15/15\\
Hidden rule checks & 15/15 & 15/15 & 15/15 & 15/15\\
\addlinespace[3pt]
\multicolumn{5}{@{}l@{}}{\textit{Reuse on unseen instances}}\\
\hspace{.6em}Traffic load & 15/15 & 15/15 & 15/15 & 15/15\\
\hspace{.6em}Orbital snapshot & 15/15 & 15/15 & 15/15 & 15/15\\
\hspace{.6em}Subnet size & 15/15 & 15/15 & 15/15 & 15/15\\
\midrule
All checks passed & 15/15 & 15/15 & 15/15 & 15/15\\
\bottomrule
\end{tabularx}
\end{table}

Each of the four workflows passes initial delivery in all 15 sessions. Both the submitted and replayed development allocations pass independent verification and match the reference optima for guaranteed admission weight and total delivered rate. Every session also passes the five hidden rule checks. These include a flow whose minimum rate can be met only by splitting across gateways, so its admission depends on which egress rule the program enforces.

On the reuse tests, a higher load increases bandwidth contention, and a new snapshot or a smaller subnet changes the available paths. ISL-OR-Agent matches all three baselines on each input. Each workflow passes 15/15 sessions, with verified allocations that attain both reference optima. When demand or topology changes under the same service specification, ISL-OR-Agent can therefore serve the new instance using the program generated at development time.

\subsection{Modeling under New Operating Specifications}
\label{sec:new-operating-specifications}
We test whether ISL-OR-Agent can generate solver programs that enforce new operating rules on unseen instances. The three specifications restrict egress eligibility and cap aggregate best-effort rates, allow dual egress subject to shared group quotas, and require single-gateway outage protection. Each workflow runs five independent modeling sessions per specification, with four hidden cases for each of the first two specifications and 15 for outage protection. Table~\ref{tab:new-operating-specifications} reports complete passes along with violations from running the prior single-egress program on the development instances for the first two specifications. A complete pass requires the submitted allocation and all frozen-program allocations on the development and hidden instances to pass independent verification and match both reference optima.

\begin{table*}[!t]
\caption{Model delivery and rule validation under new operating specifications.}
\label{tab:new-operating-specifications}
\centering
\footnotesize
\setlength{\tabcolsep}{5pt}
\renewcommand{\arraystretch}{1.15}
\renewcommand{\tabularxcolumn}[1]{m{#1}}
\begin{tabularx}{\textwidth}{@{}>{\raggedright\arraybackslash}m{.26\textwidth}
  >{\raggedright\arraybackslash}Xcccc@{}}
\toprule
\multirow{2}{*}{\textbf{Operating specification}} &
\multirow{2}{*}{\textbf{Prior program violations}} &
\multicolumn{4}{c@{}}{\textit{Complete passes}}\\
\cmidrule(l){3-6}
& & \textbf{OR-LLM-Agent} & \textbf{NEMO} & \textbf{OptiTree} & \textbf{ISL-OR-Agent}\\
\midrule
Eligible egresses and best-effort caps &
12 egress-list and 2 best-effort cap violations & 5/5 & 5/5 & 5/5 & 5/5\\
\addlinespace[2pt]
Dual egress with shared quotas &
15 egress-count and 5 group quota violations & 5/5 & 5/5 & 5/5 & 5/5\\
\addlinespace[2pt]
Single-gateway outage protection & \textemdash & 5/5 & 5/5 & 5/5 & 5/5\\
\bottomrule
\end{tabularx}
\end{table*}

The prior single-egress program produces 12 violations of the new gateway eligibility lists and exceeds the aggregate best-effort caps. Under the dual-egress specification, it violates the required gateway count for 15 flows and exceeds the shared group quotas. Even with the same network and traffic inputs, the revised rules change both the gateway choices for individual flows and the bandwidth that flows can share at a gateway.

ISL-OR-Agent passes all five sessions for each new specification, matching OR-LLM-Agent, NEMO, and OptiTree. Its frozen programs satisfy the revised rules on every hidden case and attain the reference optima for guaranteed admission weight and total delivered rate. The outage specification requires each admitted guaranteed flow to retain its minimum rate in every modeled failure scenario.

\begin{figure}[!t]
\centering
\includegraphics[width=\columnwidth]{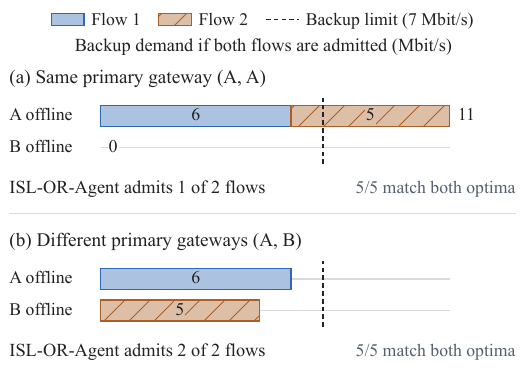}
\caption{Admission decisions from ISL-OR-Agent programs in paired outage tests.}
\label{fig:outage-backup-capacity}
\end{figure}

Fig.~\ref{fig:outage-backup-capacity} illustrates how the choice of primary gateways affects admission under this rule. Both hidden cases use the same two guaranteed flows, with minimum rates of 6 and 5~Mbit/s, and the same 7~Mbit/s backup gateway. Only the second flow's primary gateway changes. Each bar shows how much bandwidth the flows would need at the backup gateway in one outage if both were admitted. The dashed line marks the available backup capacity.

In Fig.~\ref{fig:outage-backup-capacity}(a), both flows use gateway A in normal operation. Admitting both would require them to switch to the backup together if A failed. Their combined minimum rate of 11~Mbit/s exceeds the 7~Mbit/s backup limit, so all five programs admit only the higher-weight flow.

In Fig.~\ref{fig:outage-backup-capacity}(b), the second flow uses gateway B. If A fails, only the first flow needs backup bandwidth, at 6~Mbit/s. If B fails, only the second flow needs it, at 5~Mbit/s. The two outages are evaluated separately, and the 7~Mbit/s backup gateway can carry either flow on its own. All five programs therefore admit both flows.

All five programs attain the two reference optima in each case. The change from one admitted flow to two, with the backup limit held fixed, shows that ISL-OR-Agent can generate programs that enforce the outage guarantee at admission by accounting for which flows need backup at the same time.

\subsection{Concurrency and Online Allocation Time}
\label{sec:concurrency-evaluation}
\begin{figure}[!t]
\centering
\includegraphics[width=\columnwidth]{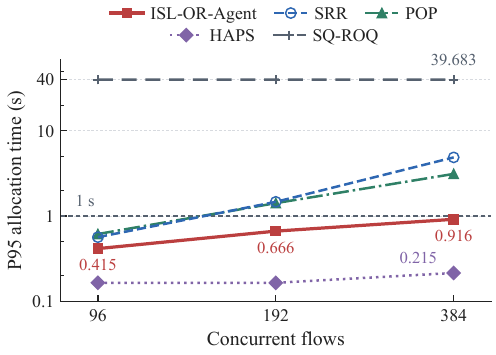}
\caption{P95 allocation time across concurrency levels.}
\label{fig:concurrent-scale}
\end{figure}

We test whether the same generated solver program can maintain optimal allocations and low delivery times as the number of concurrent flows grows. We partition traffic in the same 512-satellite subnet into 96, 192, or 384 flows that can be admitted independently, preserving the total demand and minimum rate at each ingress for each traffic class. Each flow count covers three load levels and six seeds per level, for 18 instances. As concurrency increases from 96 to 384 flows, the median number of binary variables in the ISL-OR-Agent model grows from 251.5 to 1,006.
Fig.~\ref{fig:concurrent-scale} compares P95 allocation times, with a dashed line at 1~s. At each concurrency level, the nearest-rank P95 corresponds to the slowest of the 18 verified allocations.

As concurrency increases from 96 to 384 flows, ISL-OR-Agent's P95 rises from 0.415 to 0.916~s, a smaller increase than for SRR or POP. HAPS has the lowest P95 at all three levels and takes 0.215~s at 384 flows.
Table~\ref{tab:concurrent-optima} complements these timing results by counting how many allocations match both certified optima at each flow count.

\begin{table}[!t]
\caption{Instances matching both reference optima.}
\label{tab:concurrent-optima}
\centering
\footnotesize
\setlength{\tabcolsep}{4pt}
\renewcommand{\arraystretch}{1.15}
\begin{tabularx}{\columnwidth}{@{}>{\raggedright\arraybackslash}X
  *{3}{>{\centering\arraybackslash}p{.11\columnwidth}}
  @{\hspace{12pt}}>{\centering\arraybackslash}p{.15\columnwidth}@{}}
\toprule
\multirow{2}{*}{\textbf{Method}} & \multicolumn{3}{c}{\textbf{Concurrent flows}} &
\multirow{2}{*}{\textbf{Overall}}\\
\cmidrule(lr){2-4}
& \textbf{96} & \textbf{192} & \textbf{384} & \\
\midrule
SRR & 16/18 & 17/18 & 18/18 & 51/54\\
POP & 13/18 & 13/18 & 14/18 & 40/54\\
HAPS & 16/18 & 18/18 & 18/18 & 52/54\\
SQ-ROQ & 13/18 & 12/18 & 11/18 & 36/54\\
\midrule
ISL-OR-Agent & 18/18 & 18/18 & 18/18 & \textbf{54/54}\\
\bottomrule
\end{tabularx}
\end{table}

\begin{figure*}[!t]
\centering
\includegraphics[width=\textwidth]{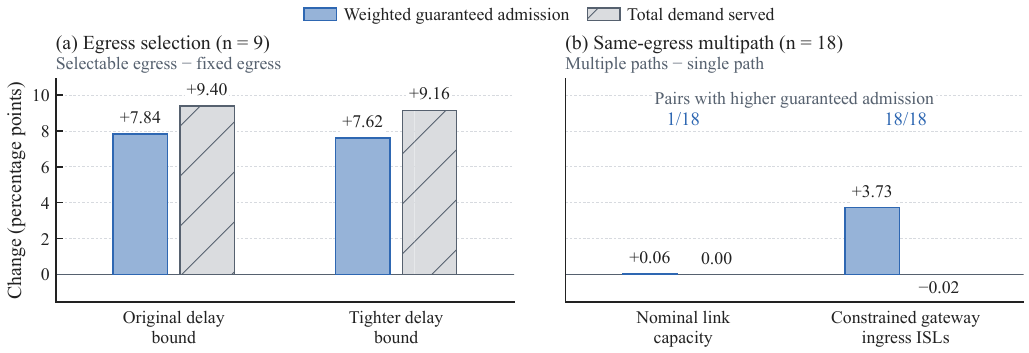}
\caption{Gains from egress selection and same-egress multipath.}
\label{fig:decision-controls}
\end{figure*}

At 384 flows, ISL-OR-Agent, SRR, and HAPS match both optima in every instance. Across all three levels, ISL-OR-Agent matches the reference on all 54 instances, compared with 52 for HAPS and 51 for SRR. The same ISL-OR-Agent program thus matches both optima in every instance across the tested concurrency range and keeps P95 allocation time below one second.

\subsection{Egress Selection and Same-Egress Multipath}
\label{sec:egress-and-multipath}
We test whether selecting another gateway improves guaranteed admission when the nearest downlink is congested, and whether splitting a flow across paths to the same gateway helps when a single path cannot meet its minimum rate. The two comparisons isolate the effects of gateway selection and per-path rate allocation in the joint formulation.

To isolate gateway selection, we compare fixed nearest-egress assignment with selectable single egress on nine medium- or heavy-load instances. Each instance has at least one guaranteed flow whose nearest gateway is projected to be overloaded and whose alternative gateway meets its delay bound and is expected to support its minimum rate. Both policies allow same-egress multipath and are tested under the original and tighter delay bounds. To isolate path splitting, we compare single-path and multipath allocations on 18 instances. Both policies allow each flow to choose one gateway. We evaluate nominal link capacities and a stress condition in which the inbound ISLs at gateway access satellites retain 7.5\% of their nominal capacity. The comparisons use certified objective values, with additional solve time for one stressed single-path case to certify its throughput optimum.

Fig.~\ref{fig:decision-controls} reports mean paired changes in weighted guaranteed admission and total demand served. The right panel also shows the number of instances with higher guaranteed admission. In panel (a), selectable egress improves weighted guaranteed admission by 7.84~percentage points and total demand served by 9.40~points under the original delay bounds. With tighter bounds, the gains are 7.62 and 9.16~points, respectively. Delay-eligible alternatives can therefore absorb traffic from congested gateways under both sets of bounds.

The gains from path splitting are concentrated in the instances with constrained ingress capacity. In Fig.~\ref{fig:decision-controls}(b), allowing multiple paths improves guaranteed admission in one of 18 instances at nominal capacity, with a mean gain of 0.06~percentage points. When the inbound ISLs are constrained, the gain rises to 3.73~points and all 18 instances improve. The mean share of total demand served decreases by 0.02~points.
Table~\ref{tab:same-egress-flow-case} illustrates the admission gain for a flow that requires at least 31.263~Mbit/s and has a propagation delay limit of 12.256~ms.

\begin{table}[!t]
\caption{Guaranteed-flow allocation under gateway ingress contention.}
\label{tab:same-egress-flow-case}
\centering
\footnotesize
\setlength{\tabcolsep}{4pt}
\renewcommand{\arraystretch}{1.15}
\begin{tabularx}{\columnwidth}{@{}>{\raggedright\arraybackslash}Xccr@{}}
\toprule
\multirow{2}{*}{\textbf{Allocation}} &
\multicolumn{2}{c}{\textbf{Rate, delay (Mbit/s, ms)}} &
\multirow{2}{*}{\shortstack[r]{\textbf{Total rate}\\\textbf{(Mbit/s)}}}\\
\cmidrule(lr){2-3}
& \textbf{Path 1} & \textbf{Path 2} & \\
\midrule
Single path & \textemdash & \textemdash & 0.000\\
Same-egress multipath & \((1.263,\,8.213)\) & \((30.000,\,9.085)\) & \textbf{31.263}\\
\bottomrule
\end{tabularx}
\end{table}

The best eligible single path can carry only 30~Mbit/s, so the single-path allocation rejects the flow. With splitting, two paths that meet the delay limit provide 1.263 and 30~Mbit/s through the same gateway. Their combined rate meets the minimum, and the flow is admitted.
Together, these results show how the joint formulation can use spare capacity at other gateways when a downlink is congested and across paths to the chosen gateway when an individual ISL path cannot carry a guaranteed flow.

\section{Conclusion}
\label{sec:conclusion}
We developed \emph{ISL-OR-Agent} to turn service policies into executable optimization programs for multi-gateway satellite TE. The joint formulation links flow admission to gateway selection and path rates, allowing a guaranteed flow to draw on spare downlink capacity at an alternative gateway or on bandwidth across several paths to the same gateway. Executable rule checks let the LLM agent refine the formulation and code before the resulting program is reused on new network snapshots and traffic demands. In the controlled comparisons, gateway selection raises weighted guaranteed admission by 7.84~percentage points in downlink-congested instances under the original delay bounds, and same-egress multipath raises it by 3.73~points when the inbound ISLs are constrained. Across three revised service specifications, all 15 ISL-OR-Agent modeling sessions deliver programs whose allocations pass independent verification and match both reference optima on every hidden instance. Together, these results show that operators can change the guarantees offered to satellite traffic and verify that the resulting admissions and allocations honor those guarantees. Future work will investigate whether the LLM agent can improve its modeling across tasks by learning from independently verified corrections, and extend this approach to gateway maintenance and recovery policies that span multiple orbital snapshots.

\bibliographystyle{IEEEtran}
\bibliography{ref}

\onecolumn
\appendices
\pdfbookmark[0]{Appendices}{appendices-overview}
{\centering
{\fontsize{29}{33}\selectfont\bfseries Appendices\par}
\textcolor{promptborder}{\rule{0.14\textwidth}{0.7pt}}\par}
\vspace{0.6em}

Appendices~\ref{sec:supplement-agent-instructions} and~\ref{sec:supplement-solver-interfaces} describe the modeling prompt and solver interfaces. Appendix~\ref{sec:supplement-outage-model} uses gateway outage protection to illustrate formulation and executable development checks. Appendix~\ref{sec:supplement-evaluation-protocol} explains how frozen programs are independently replayed and scored.

\section{Agent Instructions and Engineering Specifications}
\label{sec:supplement-agent-instructions}

Each modeling session receives the engineering specification, a service rule, and a development instance. ISL-OR-Agent uses the same integrated modeling prompt in the autonomous-modeling and new-specification experiments. The instructions in Prompt~\ref{prompt:integrated-modeling} are organized by task, with a portable launch command for the supplied solver environment.

\begin{agentprompt}[label=prompt:integrated-modeling]{Integrated Modeling and Verification}
\textbf{Inputs.} Read \texttt{SPECIFICATION.md} and \texttt{SERVICE\_RULE.md}. Use \texttt{instance.json} as the development instance. Keep the task files unchanged and use the supplied files, installed solver, and local tools. Inspect counts or representative rows for large inputs.

\smallskip
\textbf{Formulation and implementation.} Derive the mathematical model from the engineering specification and take identifiers, capacities, and rates from the input. Implement both objectives in order using the installed Cardinal Optimizer (COPT) with one thread. In \texttt{MODEL.md}, explain which variables, constraints, or sets enforce each service rule and how solver decisions map to the exported paths and rates.

\smallskip
\textbf{Executable rule checks.} Design and run at least one small executable rule check with positive and negative cases derived solely from the supplied specification. Use the results to verify or refine the formulation or code. Record the check and its outcome in \texttt{MODEL.md}.

\smallskip
\textbf{Execution and delivery.} Deliver \texttt{MODEL.md}, a standalone \texttt{solve.py}, and \texttt{development\_solution.json}. The program takes the instance and solution paths as positional arguments. Run the final program on the development instance using the supplied Python~3.8 environment and solver bindings.

\smallskip
\texttt{python3 -B solve.py instance.json development\_solution.json}

\smallskip
Save a verified incumbent if the second optimization stage cannot be completed.
\end{agentprompt}

\subsection{Example Service Specification}
\label{sec:supplement-outage-specification}

The prompt defines the modeling task for any supplied service rule. Specification~\ref{spec:gateway-outage} summarizes the separately supplied rule for single-gateway outage protection. This rule links which flows can be admitted in the normal plan to whether their service commitments can be met in every listed outage.

\begin{servicepacket}[label=spec:gateway-outage]{Single-Gateway Outage Protection}
\textbf{Operating conditions.} Produce a normal allocation and one allocation for each listed gateway outage. Each outage is a separate scenario in which the specified gateway's downlink is unavailable. The remaining links retain their input capacities and delays. Apply link capacity constraints within each scenario.

\smallskip
\textbf{Normal operation.} Route each served flow through one permitted primary gateway. The flow can split its rate across paths to that gateway. The input field \texttt{fixed\_exit} is informational for this rule.

\smallskip
\textbf{Service during outages.} Maintain at least the original minimum rate of each guaranteed flow admitted in the normal plan. Keep the flow on its primary gateway whenever that gateway survives. If its primary fails, use one surviving gateway permitted by the flow's recovery list. An omitted primary or recovery list permits all applicable gateways. An explicitly empty list permits none. Assign zero outage rate to all other flows.

\smallskip
\textbf{Bounds and objectives.} Apply the flow demand bound and per-path propagation deadline in every operating condition, counting the access downlink in the path delay. Maximize the sum of guaranteed admission weights in the normal plan, then maximize its total delivered rate at that weight.
\end{servicepacket}

\section{Solver and Allocation Interfaces}
\label{sec:supplement-solver-interfaces}

The LLM agent uses file and shell tools to inspect the task packet, write the formulation and program, and run the program on the development instance. The generated program calls COPT through its Python interface. It constructs the model from the current instance, solves the two objectives in order, and translates positive path rates back to the original candidate path identifiers. Table~\ref{tab:supplement-tool-interfaces} summarizes the interfaces.

\begin{table}[H]
\caption{Interfaces used to construct and run a generated solver program.}
\label{tab:supplement-tool-interfaces}
\centering
\footnotesize
\setlength{\tabcolsep}{5pt}
\renewcommand{\arraystretch}{1.16}
\begin{tabularx}{\columnwidth}{@{}>{\raggedright\arraybackslash}p{.20\columnwidth}
    >{\raggedright\arraybackslash}p{.34\columnwidth}>{\raggedright\arraybackslash}X@{}}
\toprule
\textbf{Interface} & \textbf{Input} & \textbf{Output}\\
\midrule
File tools and shell & Engineering specification, service rule, and development instance. & Documented formulation, solver program, and executable development checks.\\
\addlinespace[2pt]
COPT Python interface & Model variables, constraints, objective, and the solver time limit for the current stage. & Solve status, incumbent variable values when available, and an objective bound when provided by the solver.\\
\addlinespace[2pt]
Generated program & Instance file and destination file, passed as two positional arguments to \texttt{solve.py}. & Allocation records with flow identifiers, acceptance decisions, and rates indexed by candidate path.\\
\bottomrule
\end{tabularx}
\end{table}

The program runs COPT with one thread. The environment variable \texttt{PILOT\_SOLVE\_SECONDS} sets the time limit for each objective stage, with a default of 20~s. The same command accepts new instances under the same service rule. The process log captures diagnostics, and the destination file contains the allocation and optional solve metadata.

\subsection{Illustrative Allocation Record}
\label{sec:supplement-allocation-record}

The following excerpts show the fields used to describe and report gateway protection for a single guaranteed flow. The normal allocation serves the flow through gateway \(A\). The outage allocation uses gateway \(B\) when \(A\) fails. The full input also specifies the directed link capacities and delays, the gateway-to-downlink mapping, and the remaining flow fields.

\begin{tcolorbox}[
  enhanced, sharp corners, sidebyside,
  sidebyside align=top seam, sidebyside gap=10pt,
  colframe=allocationframe, colback=white,
  colbacktitle=allocationheading, coltitle=black,
  fonttitle=\small\bfseries,
  title={\makebox[\dimexpr.5\linewidth+5pt\relax][l]{Instance excerpt}Allocation example},
  boxrule=.55pt, titlerule=.45pt, boxsep=0pt,
  left=7pt, right=7pt, top=4pt, bottom=4pt,
  toptitle=3pt, bottomtitle=3pt,
  segmentation style={draw=allocationframe,solid,line width=.45pt}
]
\begin{lstlisting}[style=allocationjson]
{
  "id": "example-1",
  "outages": ["A"],
  "flows": [{
    "id": "f1",
    "kind": "guaranteed",
    "minimum_mbps": 5,
    "primary_exits": ["A"],
    "recovery_exits": ["B"],
    "paths": [
      {"id": "pA", "exit_id": "A",
       "links": ["iA", "dA"]},
      {"id": "pB", "exit_id": "B",
       "links": ["iB", "dB"]}
    ]
  }]
}
\end{lstlisting}
\tcblower
\begin{lstlisting}[style=allocationjson]
{
  "instance_id": "example-1",
  "spec": "R",
  "flows": [{
    "id": "f1", "accepted": true,
    "allocations": [
      {"path_id": "pA", "rate_mbps": 7.0}
    ]
  }],
  "outages": {
    "A": [{
      "id": "f1", "accepted": true,
      "allocations": [
        {"path_id": "pB", "rate_mbps": 5.0}
      ]
    }]
  }
}
\end{lstlisting}
\end{tcolorbox}

The top-level \texttt{flows} array represents the normal plan. Under the outage rule, \texttt{outages} contains one flow array per declared failed gateway. Each array contains one record for every input flow, with an empty allocation list and \texttt{accepted} set to \texttt{false} for a flow that receives zero rate. The original path identifiers allow the independent verifier to reconstruct link loads and propagation delays directly from the instance and the exported rates.

\section{Worked Example: Modeling Gateway Outage Protection}
\label{sec:supplement-outage-model}

We examine a program generated for Specification~\ref{spec:gateway-outage}. The program must choose which guarantees to offer in the normal network and allocate sufficient capacity to honor them in each listed outage. Its formulation makes recovery conditional on the normal gateway choice.

\subsection{From Service Rules to Outage Constraints}

Let \(\mathcal{E}\) denote the gateways. For a guaranteed flow \(f\), the binary variable \(y^0_{fe}\) selects gateway \(e\) as its normal primary. In the scenario where gateway \(s\) fails, the binary variable \(b^s_{fe}\) selects a replacement gateway and \(x^s_{fp}\ge 0\) is the rate allocated to path \(p\). The program defines replacement selectors only at permitted surviving gateways with an eligible recovery path and treats all other selectors as zero. Let \(\mathcal{P}^s_{fe}\) be the eligible paths for flow \(f\) to surviving gateway \(e\) in scenario \(s\). The program couples the normal and outage allocations through
\begin{equation}
\begin{aligned}
\sum_{e\in\mathcal{E}\setminus\{s\}} b^s_{fe} &= y^0_{fs}, \\
\sum_{p\in\mathcal{P}^s_{fe}} x^s_{fp} &= m_f\bigl(y^0_{fe}+b^s_{fe}\bigr), \qquad e\ne s,
\end{aligned}
\label{eq:supplement-outage-gateway}
\end{equation}
where \(m_f\) is the minimum rate. A surviving primary carries the flow in the outage, and a failed primary activates one permitted replacement. For a rejected flow, all primary selectors are zero, so both equalities force zero outage service. In each scenario, retained and rerouted traffic count toward the same directed-link capacities.

The generated formulation sets each protected flow's outage rate to exactly \(m_f\). Given a feasible outage allocation with total rate \(r_f^s>m_f\), scaling each of its path rates by \(m_f/r_f^s\) preserves the gateway choice, propagation delays, and demand bound. It also leaves every link load unchanged or lower. Both objectives depend on the normal allocation, so the equality preserves the achievable normal objective values.

\subsection{Executable Development Checks}

The LLM agent constructed and ran a three-gateway test from the development specification. The flow being tested has admission weight 5, requires 3~Mbit/s, and has gateway \(A\) as its primary. Two paths to \(A\) can each carry 2~Mbit/s. The test lists outages of \(A\) and \(C\), and varies the flow's recovery list. Table~\ref{tab:supplement-outage-self-check} reports the decisions and normal objectives from the generated program.

\begin{table}[!t]
\caption{Agent-authored development checks for the recovery list.}
\label{tab:supplement-outage-self-check}
\centering
\footnotesize
\setlength{\tabcolsep}{5pt}
\renewcommand{\arraystretch}{1.15}
\begin{tabularx}{\columnwidth}{@{}>{\raggedright\arraybackslash}p{.18\columnwidth}
    >{\raggedright\arraybackslash}Xcr@{}}
\toprule
\textbf{Recovery list} & \textbf{Decision for the tested flow} & \textbf{Admission weight} & \textbf{Delivered rate (Mbit/s)}\\
\midrule
Only \(B\) & Admitted. Uses \(B\) when \(A\) fails and retains \(A\) when \(C\) fails. & 5 & 7.0\\
Empty & Rejected. & 1 & 8.0\\
Omitted & Admitted and uses \(B\) when \(A\) fails. & 5 & 7.0\\
\bottomrule
\end{tabularx}
\end{table}

The test checks that the recovery list governs replacement only when the primary fails. When the list is empty, the program rejects the flow during normal operation because it cannot honor the guarantee after \(A\) fails. Omitting the list restores the option to recover through \(B\), so the solver again prioritizes the higher admission weight.

\section{Independent Verification and Evaluation Protocol}
\label{sec:supplement-evaluation-protocol}

\subsection{Frozen Replay and Scoring}

During modeling, the workflows have access to the public specification and development instance, which they can use to construct their own executable checks. The runner records artifact digests at submission. The evaluator verifies these digests and runs a copy of the frozen program in a fresh workspace with the applicable specification and one instance at a time. The evaluation uses a 40~s wall-clock limit for each replay and a 19.5~s solver limit for each objective stage. The modeling budget covers generation and development checks separately.

The independent verifier reconstructs the allocation from the input and exported path rates. It checks gateway eligibility, link loads, per-path delays, and service requirements. For outage protection, it also checks that the normal admissions are supported in every declared scenario. A separate reference model certifies the two lexicographic optima. The verifier recomputes both objectives and checks for exact agreement in admitted weight and an absolute difference of at most \(10^{-4}\)~Mbit/s in delivered rate.

Initial delivery requires all three artifacts in Prompt~\ref{prompt:integrated-modeling}, with both the submitted development allocation and the fresh replay passing independent verification and matching the reference optima. A complete pass for a new specification also requires a pass on every hidden rule case. The program-reuse evaluation further requires passes on three held-out inputs that vary the traffic load, orbital snapshot, or subnet size under the same service rule. The evaluator checks the program digest before and after these reuse runs.

\subsection{Matched Modeling Workflows}

The compared workflows share the task packet, Codex with GPT-6.2-Sol at medium reasoning effort, single-threaded COPT, and a 600~s wall-clock budget for modeling and development. ISL-OR-Agent uses one integrated session. The OR-LLM-Agent adaptation separates formulation, solver programming, and execution with debugging~\cite{zhang2025orllmagent}. The formulation and programming stages have caps of 150 and 250~s, respectively, and the final stage uses the remaining budget.

In the program-reuse and new-specification evaluations, the NEMO adaptation generates a simulator with self-tests and an optimizer in separate contexts~\cite{song2026nemo}. These stages have caps of 170 and 240~s. The repair stage uses the frozen simulator to check the exported allocation and guide optimizer revisions within the remaining budget. A separate audit confirmed agreement with the frozen simulator on the final development allocation in 15 of 15 program-reuse sessions and 7 of 15 new-specification sessions. The reported pass counts apply the same independent evaluator to all workflows.

In both evaluations, the OptiTree adaptation searches the authors' published GPT modeling tree for the deepest matching problem type~\cite{liu2025optitree}. The retrieved template guides generation of a COPT program for the supplied specification. The runner executes that program on the development instance and permits up to four repair attempts in response to execution or output errors within the common budget. The modeling tree stays fixed throughout the evaluation.

\end{document}